 \documentclass[final,5p,times,twocolumn,authoryear]{elsarticle}

\usepackage{amssymb}
\usepackage{lipsum}
\usepackage{graphicx}
\usepackage{subcaption}
\usepackage{float}
\usepackage{amsmath}

\journal{Annals of Physics}

\begin{document}

\begin{frontmatter}



\title{Inverse Estimation of Speed of Sound using Physics-Informed Neural Networks and Linearized Euler Equations}


\author[first]{Avinash Potluri}
\author[first]{Arturo Rodriguez}
\author[first]{Venkata Sai Subbarao A. Chennapragada}
\author[first]{Tejas B.G.}

\affiliation[first]{
    organization={Department of Mechanical and Industrial Engineering, Texas A\&M University--Kingsville},
    city={Kingsville},
    state={TX},
    postcode={78363},
    country={USA}
}

\begin{abstract}
Inverse acoustic problems are important in aero- and hydro-acoustics, wave propagation, environmental acoustics, and non-intrusive material characterization, where unknown physical parameters must be inferred from limited field observations. In this work, a physics-informed inverse solver is developed to estimate the speed of sound in air from acoustic field data. The formulation is based on the one-dimensional linearized Euler equations, which govern the evolution of small-amplitude pressure and velocity perturbations in a compressible medium. A physics-informed neural network (PINN) is employed to simultaneously reconstruct the acoustic fields and identify the unknown speed of sound by minimizing a composite loss function that combines measurement consistency and governing-equation residuals. The framework uses pressure and velocity information together with boundary and initial constraints to regularize the inverse problem and improve physical consistency. The proposed methodology is assessed over a range of sound-speed cases, with particular attention to low-speed regimes where inverse estimation becomes more challenging due to reduced sensitivity and optimization difficulty. Results show that the approach can recover the unknown acoustic parameter with good accuracy in moderate and high sound-speed cases, while also highlighting the need for tailored initialization or pre-estimation strategies in low-speed regimes. The study demonstrates that physics-informed learning provides a promising route for robust inverse acoustic identification in air without requiring a full conventional numerical inversion pipeline.
\end{abstract}




\end{frontmatter}




\section{Introduction}
\label{introduction}

Acoustic wave propagation in air is fundamental to many engineering applications, including aeroacoustics, hydroacoustics, nondestructive evaluation, environmental noise analysis, duct acoustics, and inverse sensing problems. In many practical situations, the complete acoustic field is not directly available, and only sparse measurements of pressure or velocity can be obtained at a limited number of sensor locations \citep{ren2023physics}. This creates an inverse problem in which unknown physical parameters or unmeasured flow-field quantities must be inferred from incomplete observations \citep{aghamiry2022large,operto2022full,virieux2010overview,tarantola1984inversion}. Among such parameters, the speed of sound is particularly important because it governs wave travel time, phase propagation, and the dynamic coupling between pressure and particle velocity.

\vspace{0.5em}

Conventional inverse methods for acoustics typically rely on optimization procedures coupled with numerical solvers, adjoint methods, or repeated forward simulations \citep{herrmann2023use,plessix2006review}. Although these approaches can be effective, they often become computationally expensive when the inverse problem is ill-posed, when measurements are sparse, or when the governing physics must be enforced simultaneously with parameter estimation. In addition, sparse data may not be sufficient to uniquely reconstruct the wave field unless prior physical knowledge is incorporated into the learning or inversion framework. For wave propagation problems, this difficulty is especially pronounced because small errors in arrival time or phase can lead to large reconstruction errors in the inferred solution.

\vspace{0.5em}

Physics-informed neural networks (PINNs) provide a promising alternative for such problems by embedding the governing differential equations directly into the training process \citep{raissi2019physics}. Instead of learning only from data, PINNs approximate the solution field with a neural network and enforce the underlying conservation laws through automatic differentiation \citep{raissi2017physics,zhu2021general}. This makes them particularly attractive for inverse acoustics, where both field reconstruction and parameter estimation must remain consistent with wave physics \citep{rudy2017data}. By combining sparse observations with partial differential equation residuals, PINNs can reduce dependence on dense measurement sets and offer a unified framework for solving forward and inverse problems \citep{karniadakis2021physics}.

\vspace{0.5em}

In the present work, a PINN-based methodology is developed for a one-dimensional inverse acoustic problem in air. The objective is to estimate the unknown sound speed from sparse pressure and particle-velocity measurements while simultaneously reconstructing the spatio-temporal acoustic field \citep{olivieri2024physics,chen2024acoustic}. The governing model is based on the linearized Euler equations in pressure-velocity form \citep{cai2021physics,giles1990nonreflecting}. Synthetic reference data are generated from a right-traveling Ricker-wavelet excitation, and sparse sensor observations are extracted from this analytical solution for training and validation. In addition to standard data mismatch terms, the formulation incorporates physics residual losses, boundary-condition enforcement, waveform trace matching, and arrival-time constraints to improve robustness in the inverse estimation process \citep{rasht2022physics}.

\vspace{0.5em}

A bounded slowness parameterization is introduced so that the inferred sound speed remains physically admissible during optimization. Furthermore, a two-stage training strategy is employed in which early training emphasizes waveform alignment and arrival-time consistency, followed by stronger physics enforcement over the full time domain. This combination allows the neural network to first capture the dominant propagation behavior and then refine the solution so that it satisfies the governing acoustic equations more accurately.

\vspace{0.5em}

The main contribution of this work is the development of a hybrid inverse PINN framework for sound-speed estimation from sparse acoustic measurements. The proposed approach does not only recover the scalar propagation parameter, but also reconstructs the corresponding pressure, particle velocity, and density perturbation fields in a physically consistent manner. The study therefore serves as a computational validation of PINN-based inverse acoustics and provides a foundation for future extensions to more complex multidimensional and experimentally measured wave systems.

\section{Governing Physics of Acoustic Wave Propagation}

\subsection{Assumptions for Linear Acoustics in Air}

\vspace{0.5em}

The present study considers one-dimensional acoustic wave propagation in air under the framework of linear acoustics. The formulation is based on the assumption that the acoustic disturbances are small relative to the ambient state, so that the governing compressible flow equations can be linearized about a quiescent uniform medium \citep{blackstock2000fundamentals}. Let the ambient state be defined by constant density $\rho_0$, pressure $p_0$, and zero mean velocity. The acoustic quantities are then represented as small perturbations superimposed on this base state.

\vspace{0.5em}

The principal assumptions used in this work are as follows:
\begin{enumerate}
    \item The acoustic medium is homogeneous and initially at rest.
    \item The perturbations in pressure, density, and particle velocity are sufficiently small for linearization to remain valid.
    \item The wave motion is one-dimensional, with all variations occurring only along the spatial coordinate $x$.
    \item Viscous and thermal dissipation effects are neglected.
    \item The thermodynamic response is assumed to be locally isentropic, which permits closure through the relation between pressure and density perturbations.
\end{enumerate}

Under these assumptions, the acoustic field can be described using linearized conservation laws. This is appropriate for the present inverse problem because the goal is to recover the sound speed and the corresponding acoustic field from sparse measurements while preserving the underlying wave physics \citep{pierce2019acoustics, morse1986theoretical}.

\subsection{Linearized Euler Equations}

Starting from the compressible Euler equations and linearizing about a uniform stationary base state, the one-dimensional linear acoustic system may be written in terms of density perturbation $\rho'(x,t)$, particle velocity $u(x,t)$, and pressure perturbation $p(x,t)$ \citep{jagtap2020extended, bogey2002computation}. The linearized continuity equation is

\begin{equation}
\frac{\partial \rho'}{\partial t} + \rho_0 \frac{\partial u}{\partial x} = 0
\end{equation}

and the linearized momentum equation is

\begin{equation}
\frac{\partial u}{\partial t} + \frac{1}{\rho_0}\frac{\partial p}{\partial x} = 0.
\end{equation}

To close the system, the acoustic perturbations are related through the linear isentropic constitutive relation \citep{kinsler2000fundamentals,jagtap2020conservative}

\begin{equation}
p = c^2 \rho',
\end{equation}

where $c$ is the speed of sound. In the present work, $c$ is the unknown parameter to be estimated in the inverse problem.

\vspace{0.5em}

Substituting the constitutive relation into the continuity equation gives

\begin{equation}
\frac{1}{c^2}\frac{\partial p}{\partial t} + \rho_0 \frac{\partial u}{\partial x} = 0,
\end{equation}

which can be rearranged as

\begin{equation}
\frac{\partial p}{\partial t} + \rho_0 c^2 \frac{\partial u}{\partial x} = 0.
\end{equation}

Therefore, the governing one-dimensional linearized Euler equations used in this study are

\begin{equation}
\frac{\partial p}{\partial t} + \rho_0 c^2 \frac{\partial u}{\partial x} = 0
\end{equation}

and

\begin{equation}
\frac{\partial u}{\partial t} + \frac{1}{\rho_0}\frac{\partial p}{\partial x} = 0.
\end{equation}

These are the exact equations enforced in the PINN through the physics residuals.

\subsection{Pressure--Velocity Formulation}

\vspace{0.5em}

For the inverse framework developed in this work, the acoustic system is written in first-order pressure--velocity form. This choice is especially convenient for physics-informed learning because the neural network directly predicts the two primary field variables,

\begin{equation}
p(x,t), \qquad u(x,t),
\end{equation}

and the governing equations are imposed as residual constraints.

\vspace{0.5em}

Defining the residuals of the linearized acoustic equations as

\begin{equation}
f_1(x,t) = \frac{\partial p}{\partial t} + \rho_0 c^2 \frac{\partial u}{\partial x}
\end{equation}

and

\begin{equation}
f_2(x,t) = \frac{\partial u}{\partial t} + \frac{1}{\rho_0}\frac{\partial p}{\partial x},
\end{equation}

the exact acoustic solution satisfies

\begin{equation}
f_1(x,t) = 0, \qquad f_2(x,t) = 0.
\end{equation}

In the PINN implementation, these derivatives are evaluated by automatic differentiation with respect to the space--time inputs. The network is therefore trained not only to fit sparse sensor data, but also to minimize the violations of these two governing equations throughout the computational domain.

\vspace{0.5em}

The pressure--velocity formulation is advantageous because it preserves the direct coupling between kinematic and thermodynamic acoustic quantities, and it avoids the need to work only with a second-order scalar wave equation. This is consistent, where pressure and particle velocity are the primary network outputs.

\subsection{Relation Between Pressure, Velocity, and Density Perturbation}

The acoustic variables are physically coupled. In the present formulation, pressure and density perturbation are connected through the linear isentropic relation \citep{ewert2003acoustic,pierce2019acoustics}

\begin{equation}
p = c^2 \rho'.
\end{equation}

Hence, the density perturbation may be written as

\begin{equation}
\rho' = \frac{p}{c^2}.
\end{equation}

This relation is used to reconstruct the density perturbation field after the pressure field and sound speed are obtained.

\vspace{0.5em}

For a one-dimensional right-traveling acoustic wave in a uniform medium, pressure and particle velocity are additionally related through the characteristic impedance of the medium. The corresponding relation is \citep{kinsler2000fundamentals}

\begin{equation}
u = \frac{p}{\rho_0 c}.
\end{equation}

This expression shows that the particle velocity scales with pressure through the acoustic impedance $\rho_0 c$. It is also the relation used in the boundary treatment of the present model.

\vspace{0.5em}

Thus, the three perturbation quantities are connected as follows:

\begin{equation}
p = c^2 \rho', \qquad
u = \frac{p}{\rho_0 c}, \qquad
\rho' = \frac{p}{c^2}.
\end{equation}

These expressions are important because the inverse problem primarily learns pressure and velocity while recovering the unknown sound speed, and the density perturbation is then obtained in a physically consistent way from the recovered solution.

\subsection{Initial and Boundary Conditions}

\vspace{0.5em}

To validate the inverse methodology, synthetic reference data are generated using an analytical one-way right-going acoustic wave \citep{gholamy2014ricker, wang2015ricker,morse1986theoretical}. The pressure field is defined as

\begin{equation}
p(x,t) = s\left(t - \frac{x}{c}\right),
\end{equation}

where $s(\cdot)$ represents the source waveform and $c$ is the sound speed. In this study, the source is chosen as a Ricker wavelet, written as

\begin{equation}
s(\tau) = A\left[1 - 2\left(\pi f_0(\tau - t_0)\right)^2\right]
\exp\left[-\left(\pi f_0(\tau - t_0)\right)^2\right],
\end{equation}

where $A$ is the amplitude, $f_0$ is the dominant frequency, and $t_0$ is the time shift controlling the pulse center.

\vspace{0.5em}

Using this pressure definition, the associated analytical fields are

\begin{equation}
u(x,t) = \frac{p(x,t)}{\rho_0 c},
\end{equation}

\begin{equation}
\rho'(x,t) = \frac{p(x,t)}{c^2}.
\end{equation}

Since the reference solution is a right-going traveling wave, the initial state at $t=0$ is implicitly determined by the analytical waveform evaluated at that time. In other words, the initial pressure, velocity, and density perturbation fields are those corresponding to the chosen Ricker pulse shifted according to the travel-time relation $x/c$.

\vspace{0.5em}

At the boundaries, the formulation uses an outgoing-wave impedance condition consistent with right-propagating acoustics. This condition is written as

\begin{equation}
u = \frac{p}{\rho_0 c}.
\end{equation}

In the PINN, this boundary relation is enforced as a loss term at the domain boundaries. Physically, it represents a non-reflecting or outgoing-wave condition for the one-dimensional right-traveling pulse used in the validation problem. This treatment is consistent with the synthetic analytical solution and helps maintain compatibility between the learned fields and the underlying propagation physics \citep{schmid2024physics,engquist1977absorbing,giles1990nonreflecting}.

\section{Inverse Problem Formulation}

\subsection{Definition of the Unknown Parameter}

\vspace{0.5em}

The inverse problem considered in this study is the estimation of the acoustic wave speed in air from sparse spatio-temporal measurements. The unknown parameter is the sound speed,
\begin{equation}
c,
\end{equation}
which governs the propagation of the acoustic disturbance through the linearized Euler equations. In the forward model, $c$ appears explicitly in the pressure equation,
\begin{equation}
\frac{\partial p}{\partial t} + \rho_0 c^2 \frac{\partial u}{\partial x} = 0,
\end{equation}
and also in the constitutive relation between pressure and density perturbation,
\begin{equation}
p = c^2 \rho'.
\end{equation}

Therefore, the value of $c$ directly affects the wave travel time, the phase of the acoustic signal, and the coupling between pressure, particle velocity, and density perturbation. In the present inverse setting, $\rho_0$ is assumed known and constant, while $c$ is treated as the only unknown physical parameter to be inferred.

\vspace{0.5em}

For physical admissibility, the sound speed is constrained to remain within prescribed bounds,
\begin{equation}
c_{\min} \le c \le c_{\max}.
\end{equation}
This bounded formulation ensures that the recovered solution remains consistent with realistic acoustic propagation in air. Although the neural network predicts the acoustic fields, the inversion objective is centered on recovering this scalar propagation parameter and using it to reconstruct the complete pressure, velocity, and density perturbation fields.

\subsection{Sparse Sensor Measurement Setup}

The inverse problem is driven by sparse measurements collected at a limited number of sensor locations within the one-dimensional computational domain. Let the domain be
\begin{equation}
x \in [0,L], \qquad t \in [0,T].
\end{equation}
A finite set of sensor locations is defined as
\begin{equation}
\mathcal{S} = \{x_1, x_2, \dots, x_{N_s}\},
\end{equation}
where $N_s$ is the number of sensors. In the present study, the sensors are placed at selected interior locations of the domain, and each sensor records time histories of the acoustic variables.

The sparse measurement set may be written as
\begin{equation}
\mathcal{D} =
\left\{
\left(x_j,t_n,p^{obs}(x_j,t_n),u^{obs}(x_j,t_n)\right)
\right\},
\end{equation}
for
\begin{equation}
j=1,2,\dots,N_s, \qquad n=1,2,\dots,N_t,
\end{equation}
where $p^{obs}$ and $u^{obs}$ denote the observed pressure and particle velocity, respectively. In the implementation, these observations are extracted from the analytical reference solution at the sensor locations and may optionally include noise to emulate measurement uncertainty.

\vspace{0.5em}

Because the measurements are only available at a small number of spatial points, the data are insufficient by themselves to define the full acoustic field uniquely over the entire domain. This motivates the use of a physics-informed framework in which sparse sensor data are supplemented by the governing equations and boundary constraints \citep{shukla2020physics}.

\vspace{0.5em}

In addition to the raw waveforms, travel-time information is also embedded through the observed arrival times at each sensor. Denoting the arrival time at sensor $x_j$ by $t^{obs}_{a,j}$, these quantities provide additional information about the propagation speed and improve the robustness of the inverse estimation.

\subsection{Forward and Inverse Problem Distinction}

The present framework distinguishes clearly between the forward acoustic problem and the inverse acoustic problem.

\vspace{0.5em}

In the \emph{forward problem}, the sound speed $c$, ambient density $\rho_0$, source waveform, and boundary conditions are assumed known. The task is then to determine the acoustic fields
\begin{equation}
p(x,t), \qquad u(x,t), \qquad \rho'(x,t),
\end{equation}
that satisfy the governing equations over the computational domain. For the validation problem used in this work, the forward solution is generated analytically as a right-traveling wave,
\begin{equation}
p(x,t) = s\left(t-\frac{x}{c}\right),
\end{equation}
with associated fields
\begin{equation}
u(x,t) = \frac{p(x,t)}{\rho_0 c},
\end{equation}
and
\begin{equation}
\rho'(x,t) = \frac{p(x,t)}{c^2}.
\end{equation}
This forward solution provides the synthetic reference data from which sparse sensor measurements are extracted.

\vspace{0.5em}

In the \emph{inverse problem}, the complete field is no longer assumed known. Instead, only sparse observations at selected sensor locations are available, while the sound speed is unknown. The task is to infer $c$ and reconstruct the corresponding acoustic fields throughout the full space-time domain. Thus, the inverse formulation can be expressed as follows:

\begin{quote}
Given sparse observations of pressure and particle velocity, determine the unknown sound speed and recover the physically consistent acoustic field.
\end{quote}

This distinction is important because the forward problem is a direct simulation problem with known parameters, whereas the inverse problem is a parameter-estimation and field-reconstruction problem under incomplete information.

\subsection{Objective of Reconstructing Sound Speed and Acoustic Fields}

The overall objective of the present work is twofold. First, the framework seeks to estimate the unknown sound speed,
\begin{equation}
c^{*},
\end{equation}
from sparse acoustic measurements. Second, it aims to reconstruct the full spatio-temporal acoustic fields,
\begin{equation}
p(x,t), \qquad u(x,t), \qquad \rho'(x,t),
\end{equation}
in a manner that is consistent with both the observed data and the governing physics.

\vspace{0.5em}

Mathematically, the inverse objective can be viewed as finding a solution that minimizes the discrepancy between observed and predicted measurements while satisfying the linearized acoustic equations. Denoting the predicted fields by
\begin{equation}
p^{pred}(x,t), \qquad u^{pred}(x,t),
\end{equation}
the inverse problem may be summarized as the search for
\begin{equation}
\left\{ c^{*},\, p^{pred}(x,t),\, u^{pred}(x,t) \right\}
\end{equation}
such that:
\begin{enumerate}
    \item the predicted waveforms agree with the sparse sensor observations,
    \item the predicted arrival times are consistent with the measured propagation behavior,
    \item the reconstructed fields satisfy the linearized Euler equations, and
    \item the solution respects the prescribed boundary behavior.
\end{enumerate}

Once $p^{pred}(x,t)$ and the estimated sound speed $c^{*}$ are obtained, the density perturbation is recovered using
\begin{equation}
\rho'^{pred}(x,t) = \frac{p^{pred}(x,t)}{(c^{*})^2}.
\end{equation}

Hence, the inverse formulation is not limited to scalar parameter identification alone. It also provides a full-field reconstruction of the acoustic response, which is valuable for understanding wave propagation behavior in regions where no direct measurements are available. This combined parameter-estimation and field-recovery capability is a central advantage of the proposed PINN-based framework.

\section{PINN Formulation}

\subsection{Neural Network Input--Output Mapping}

The inverse acoustic problem is solved using a physics-informed neural network (PINN), in which a fully connected feed-forward neural network is used to approximate the unknown space--time acoustic fields. In the present work, the network takes the spatial coordinate and time as inputs and returns the acoustic pressure and particle velocity as outputs. The mapping may be written as
\begin{equation}
\mathcal{N}_{\theta} : (x,t) \mapsto \left[\hat{p}(x,t), \hat{u}(x,t)\right],
\end{equation}
where $\theta$ denotes the collection of trainable network parameters, including weights and biases, and $\hat{p}$ and $\hat{u}$ are the PINN predictions of pressure and particle velocity, respectively.

\vspace{0.5em}

In the implemented model, the network consists of multiple hidden layers with nonlinear activation functions, followed by a final linear output layer with two neurons \citep{jagtap2020locally}. The hidden layers provide the expressive capacity required to represent the propagating wave field, while the final linear layer permits unconstrained real-valued predictions for pressure and velocity. In the present notebook, the default architecture uses four hidden layers with $64$ neurons per layer and the hyperbolic tangent activation function. This choice is well suited for smooth wavefield approximation because $\tanh(\cdot)$ is differentiable, bounded, and convenient for automatic differentiation, which is central to PINN training.

\vspace{0.5em}

The reason for predicting pressure and velocity directly, rather than using only a second-order scalar wave equation, is that the governing model itself is written in first-order pressure--velocity form. Therefore, the neural network is aligned with the structure of the governing equations. This allows the network outputs to be compared directly against sensor measurements and also allows the governing equations to be enforced in their natural coupled form.

\vspace{0.5em}

The inverse solution is therefore represented by the pair
\begin{equation}
\hat{p}(x,t) = \mathcal{N}_{\theta}^{(1)}(x,t), 
\qquad
\hat{u}(x,t) = \mathcal{N}_{\theta}^{(2)}(x,t),
\end{equation}
where $\mathcal{N}_{\theta}^{(1)}$ and $\mathcal{N}_{\theta}^{(2)}$ denote the two output components of the network. Once these fields are learned, the density perturbation is reconstructed from the constitutive relation, as discussed later in the formulation.

\vspace{0.5em}

This input--output structure is particularly useful in inverse acoustics because it enables a single network to simultaneously perform:
\begin{enumerate}
    \item field approximation over the full spatio-temporal domain,
    \item parameter estimation through the unknown sound speed, and
    \item enforcement of physical constraints through residual minimization.
\end{enumerate}

\subsection{Physics Residuals from the Governing Equations}

The central idea of a PINN is that the neural network should not only match the available data, but also satisfy the governing equations of the underlying physical system. In the present problem, the governing equations are the one-dimensional linearized Euler equations in pressure--velocity form:
\begin{equation}
\frac{\partial p}{\partial t} + \rho_0 c^2 \frac{\partial u}{\partial x} = 0,
\end{equation}
\begin{equation}
\frac{\partial u}{\partial t} + \frac{1}{\rho_0}\frac{\partial p}{\partial x} = 0,
\end{equation}
where $\rho_0$ is the ambient density and $c$ is the sound speed.

\vspace{0.5em}

To embed these equations into the learning process, the predicted fields $\hat{p}(x,t)$ and $\hat{u}(x,t)$ are substituted into the governing equations to form residuals. These residuals measure the degree to which the neural network violates the acoustic equations at any point in the domain. The residuals are defined as
\begin{equation}
f_1(x,t;\theta,c) =
\frac{\partial \hat{p}}{\partial t}
+
\rho_0 c^2 \frac{\partial \hat{u}}{\partial x},
\end{equation}
\begin{equation}
f_2(x,t;\theta,c) =
\frac{\partial \hat{u}}{\partial t}
+
\frac{1}{\rho_0}\frac{\partial \hat{p}}{\partial x}.
\end{equation}

For the exact acoustic solution, both residuals must vanish:
\begin{equation}
f_1(x,t;\theta,c) = 0,
\qquad
f_2(x,t;\theta,c) = 0.
\end{equation}

In the code, these derivatives are computed using automatic differentiation through TensorFlow gradient tapes. This is a major reason for choosing a PINN approach: once the neural network is differentiable with respect to its inputs, spatial and temporal derivatives can be evaluated exactly through the computational graph, without resorting to finite difference approximations on the neural network output.

\vspace{0.5em}

The residuals are evaluated at collocation points sampled throughout the interior of the domain. If the collocation set is denoted by
\begin{equation}
\{(x_f^{(i)},t_f^{(i)})\}_{i=1}^{N_f},
\end{equation}
then the PDE residual losses are defined as mean-squared residuals over these points:
\begin{equation}
\mathcal{L}_{f_1}
=
\frac{1}{N_f}
\sum_{i=1}^{N_f}
\left(
f_1\bigl(x_f^{(i)},t_f^{(i)};\theta,c\bigr)
\right)^2,
\end{equation}
\begin{equation}
\mathcal{L}_{f_2}
=
\frac{1}{N_f}
\sum_{i=1}^{N_f}
\left(
f_2\bigl(x_f^{(i)},t_f^{(i)};\theta,c\bigr)
\right)^2.
\end{equation}

The use of physics residuals serves two important purposes. First, it regularizes the inverse problem by enforcing a physically meaningful solution even in regions where no measurements are available. Second, it prevents the network from merely interpolating sensor data in an arbitrary way. Instead, the solution must remain consistent with the linearized acoustic propagation model across the entire domain.

\subsection{Bounded Slowness Parameterization for Sound Speed}

The unknown physical parameter in the present inverse problem is the sound speed $c$. Rather than optimizing $c$ directly, the implemented method uses a bounded \emph{slowness} parameterization. Slowness is defined as
\begin{equation}
s = \frac{1}{c}.
\end{equation}

This transformation is useful because wave travel time is directly related to slowness, and inverse wave-propagation problems are often more naturally expressed in terms of travel time than wave speed \citep{tam1993dispersion}. In addition, the slowness parameterization makes it easier to impose physical bounds on the admissible sound speed.

\vspace{0.5em}

Let the allowable range of sound speed be
\begin{equation}
c_{\min} \le c \le c_{\max}.
\end{equation}
The corresponding bounds in slowness are
\begin{equation}
s_{\min} = \frac{1}{c_{\max}},
\qquad
s_{\max} = \frac{1}{c_{\min}}.
\end{equation}

An unconstrained trainable scalar $a \in \mathbb{R}$ is then introduced, and the bounded slowness is defined through a sigmoid transform:
\begin{equation}
s(a)
=
s_{\min}
+
\left(s_{\max}-s_{\min}\right)\sigma(a),
\end{equation}
where
\begin{equation}
\sigma(a)=\frac{1}{1+e^{-a}}
\end{equation}
is the logistic sigmoid function. The sound speed is recovered from the learned slowness as
\begin{equation}
c(a)=\frac{1}{s(a)}.
\end{equation}

This construction ensures that the recovered sound speed always remains within the prescribed physical interval, regardless of the optimizer updates. This is preferable to directly updating $c$ without constraints, because direct unconstrained optimization can produce nonphysical values such as negative or unrealistically large sound speeds during training.

\vspace{0.5em}

Another important reason for using bounded slowness is numerical stability. In the governing equations, the sound speed enters nonlinearly through the factor $c^2$. By parameterizing the inverse variable through a bounded scalar transform, the optimization is made more stable and the inverse search is restricted to physically meaningful candidates.

\vspace{0.5em}

Thus, the inverse optimization is not carried out over $c$ directly, but over the neural network parameters $\theta$ and the scalar latent variable $a$. The recovered sound speed is then
\begin{equation}
c^{*}=c(a^{*}),
\end{equation}
where $a^{*}$ is the optimizer solution corresponding to the minimum of the total loss.

\subsection{Sensor Data Loss}

The sparse sensor measurements provide the observational information required for the inverse problem. In the present setup, sensors are located at selected spatial positions in the one-dimensional domain, and each sensor records pressure and particle-velocity time histories. These measurements are extracted from the analytical reference solution and used as supervised training targets.

\vspace{0.5em}

Let the sensor dataset be denoted by
\begin{equation}
\mathcal{D} =
\left\{
\left(x_j,t_n,p^{obs}_{j,n},u^{obs}_{j,n}\right)
\right\},
\end{equation}
for
\begin{equation}
j=1,\dots,N_s,
\qquad
n=1,\dots,N_t,
\end{equation}
where $N_s$ is the number of sensors and $N_t$ is the number of temporal samples per sensor.

\vspace{0.5em}

At each sensor-time pair, the neural network predicts
\begin{equation}
\hat{p}_{j,n} = \hat{p}(x_j,t_n),
\qquad
\hat{u}_{j,n} = \hat{u}(x_j,t_n).
\end{equation}

The pointwise sensor data losses are defined using mean-squared error:
\begin{equation}
\mathcal{L}_{p}
=
\frac{1}{N_s N_t}
\sum_{j=1}^{N_s}\sum_{n=1}^{N_t}
\left(
p^{obs}_{j,n}-\hat{p}_{j,n}
\right)^2,
\end{equation}
\begin{equation}
\mathcal{L}_{u}
=
\frac{1}{N_s N_t}
\sum_{j=1}^{N_s}\sum_{n=1}^{N_t}
\left(
u^{obs}_{j,n}-\hat{u}_{j,n}
\right)^2.
\end{equation}

These terms penalize direct mismatches between the measured and predicted sensor values. In the current implementation, velocity data are retained, so both pressure and velocity losses are active during training. If velocity measurements are not available, the formulation can still be used with $\mathcal{L}_u$ omitted.

\vspace{0.5em}

The sensor data loss is essential because it anchors the PINN to the observed acoustic response. Without this term, the network could satisfy the governing equations but drift toward a physically admissible solution that does not agree with the measured waveforms. Conversely, if only the data loss were used without the physics losses, the network would behave like a standard regression model and would not necessarily produce a physically valid field between sensor locations. Therefore, the sensor data loss provides the observational constraint that makes the inverse identification problem meaningful.

\subsection{Arrival-Time Mismatch Loss}

In inverse acoustics, the sound speed strongly influences the wave travel time. For this reason, arrival information is especially informative for estimating $c$. The present formulation therefore includes a dedicated arrival-time mismatch loss in addition to the pointwise data loss.

\vspace{0.5em}

For each sensor, an observed arrival time is extracted from the pressure signal. In the notebook, this is done by locating the time at which the squared pressure signal reaches its maximum, i.e.,
\begin{equation}
t_{a,j}^{obs}
=
\operatorname*{arg\,max}_{t}
\left(
p^{obs}(x_j,t)
\right)^2.
\end{equation}

A direct $\arg\max$ operation is not differentiable, and therefore it is not suitable for gradient-based learning. To overcome this difficulty, the predicted arrival time is computed through a differentiable soft-peak operator. Let the predicted pressure trace at sensor $x_j$ be $\hat{p}(x_j,t_n)$. Define the normalized energy-like quantity
\begin{equation}
E_{j,n}
=
\frac{\hat{p}(x_j,t_n)^2}
{\max\limits_{m}\hat{p}(x_j,t_m)^2 + \varepsilon},
\end{equation}
where $\varepsilon$ is a small positive number introduced for numerical stability \citep{yu2022gradient}.

\vspace{0.5em}

A softmax weighting is then applied in time:
\begin{equation}
w_{j,n}
=
\frac{\exp(\beta E_{j,n})}
{\sum\limits_{m=1}^{N_t}\exp(\beta E_{j,m})},
\end{equation}
where $\beta>0$ is a sharpness parameter controlling how closely the soft peak approximates the hard maximum. The predicted arrival time is then defined as the weighted temporal average
\begin{equation}
t_{a,j}^{pred}
=
\sum_{n=1}^{N_t} w_{j,n}\, t_n.
\end{equation}

The arrival-time mismatch loss is therefore
\begin{equation}
\mathcal{L}_{arrival}
=
\frac{1}{N_s}
\sum_{j=1}^{N_s}
\left(
t_{a,j}^{pred}-t_{a,j}^{obs}
\right)^2.
\end{equation}

This loss is especially important because the pointwise data mismatch alone may not provide a sufficiently strong gradient for accurate sound-speed recovery, particularly when the initial guess is poor. The arrival-time loss focuses directly on one of the most informative features of a propagating acoustic signal: the time at which the dominant pulse reaches each sensor. This gives the optimizer a strong travel-time-based correction mechanism for the sound speed.

\vspace{0.5em}

In the code, the softmax sharpness parameter is set to a fixed value, which makes the predicted arrival time differentiable while remaining sufficiently localized around the dominant pulse. This is a deliberate compromise between numerical smoothness and physical interpretability.

\subsection{Trace-Correlation Loss}

\vspace{0.5em}

While pointwise mean-squared error compares amplitudes sample by sample, it may not fully capture the similarity of waveform shape between the predicted and observed traces. In inverse wave problems, two signals can have similar physical content even if small amplitude or phase differences cause a large MSE. To address this, the present formulation includes a trace-correlation loss.

\vspace{0.5em}

For each sensor, the predicted and observed pressure traces are first centered by subtracting their temporal means:
\begin{equation}
\tilde{p}^{pred}_{j,n}
=
\hat{p}(x_j,t_n)
-
\frac{1}{N_t}\sum_{m=1}^{N_t}\hat{p}(x_j,t_m),
\end{equation}
\begin{equation}
\tilde{p}^{obs}_{j,n}
=
p^{obs}(x_j,t_n)
-
\frac{1}{N_t}\sum_{m=1}^{N_t}p^{obs}(x_j,t_m).
\end{equation}

The correlation coefficient for the pressure trace at sensor $j$ is then defined as
\begin{equation}
\mathrm{corr}_{p,j}
=
\frac{
\sum\limits_{n=1}^{N_t}
\tilde{p}^{pred}_{j,n}\tilde{p}^{obs}_{j,n}
}{
\sqrt{
\sum\limits_{n=1}^{N_t}
\left(\tilde{p}^{pred}_{j,n}\right)^2
+\varepsilon
}
\sqrt{
\sum\limits_{n=1}^{N_t}
\left(\tilde{p}^{obs}_{j,n}\right)^2
+\varepsilon
}
}.
\end{equation}

The pressure trace-correlation loss is then
\begin{equation}
\mathcal{L}_{trace,p}
=
\frac{1}{N_s}
\sum_{j=1}^{N_s}
\left(
1-\mathrm{corr}_{p,j}
\right).
\end{equation}

When velocity data are available, the same construction is applied to the velocity traces:
\begin{equation}
\mathcal{L}_{trace,u}
=
\frac{1}{N_s}
\sum_{j=1}^{N_s}
\left(
1-\mathrm{corr}_{u,j}
\right),
\end{equation}
and the total trace-correlation loss becomes
\begin{equation}
\mathcal{L}_{trace}
=
\mathcal{L}_{trace,p}
+
\mathcal{L}_{trace,u}.
\end{equation}

The purpose of this term is to enforce waveform similarity in a normalized manner. In other words, it encourages the predicted and observed traces to have similar shape, even when small shifts or scale differences exist. This is particularly valuable in acoustic inversion because the physical information carried by a wave is strongly encoded in the waveform pattern, not only in individual pointwise values.

\vspace{0.5em}

This loss was used in the present formulation because the inverse problem is driven by sparse sensor signals. Under sparse sampling, waveform shape becomes a highly informative feature, and correlation-based matching can substantially improve robustness beyond pointwise MSE alone.

\subsection{Boundary Condition Loss}

\vspace{0.5em}

The synthetic acoustic problem considered in this work is a one-way right-traveling wave. For such a wave in a uniform medium, pressure and particle velocity satisfy the outgoing-wave impedance relation
\begin{equation}
u = \frac{p}{\rho_0 c}.
\end{equation}

To ensure that the PINN remains compatible with this wave-propagation behavior at the boundaries, a boundary loss is imposed at both ends of the domain. Let the boundary sets be denoted by
\begin{equation}
\Gamma_0 = \{(0,t)\},
\qquad
\Gamma_L = \{(L,t)\}.
\end{equation}
At boundary points, the predicted fields must satisfy
\begin{equation}
\hat{u}(x_b,t_b)
=
\frac{\hat{p}(x_b,t_b)}{\rho_0 c},
\qquad
x_b \in \{0,L\}.
\end{equation}

The boundary loss at a given boundary sample set is defined as
\begin{equation}
\mathcal{L}_{bc}^{(b)}
=
\frac{1}{N_b}
\sum_{i=1}^{N_b}
\left(
\hat{u}(x_b^{(i)},t_b^{(i)})
-
\frac{\hat{p}(x_b^{(i)},t_b^{(i)})}{\rho_0 c}
\right)^2.
\end{equation}

The total boundary loss is then taken as the average of the losses at the left and right boundaries:
\begin{equation}
\mathcal{L}_{bc}
=
\frac{1}{2}
\left(
\mathcal{L}_{bc}^{(0)}
+
\mathcal{L}_{bc}^{(L)}
\right).
\end{equation}

This term is included because sparse sensor data alone do not constrain the solution behavior at the boundaries. By imposing the outgoing-wave impedance relation, the network is guided toward a solution that remains consistent with the analytical traveling-wave validation problem. This reduces the possibility of learning spurious reflections or nonphysical boundary behavior \citep{bayliss1980radiation}.

\subsection{Total Loss Function}

\vspace{0.5em}

The final PINN objective combines the data mismatch terms, physics residual terms, travel-time mismatch, waveform correlation, and boundary enforcement into a single scalar loss function. The overall optimization problem is
\begin{equation}
(\theta^{*},a^{*})
=
\operatorname*{arg\,min}_{\theta,a}
\;
\mathcal{L}_{total}(\theta,a),
\end{equation}
where the recovered sound speed is obtained from $a^{*}$ through the bounded slowness transformation.

The total loss is written as:
\begin{align}
\mathcal{L}_{total}
&=
w_{data}\left(\mathcal{L}_{p}+\mathcal{L}_{u}\right)
+
w_{trace}\mathcal{L}_{trace}
+
w_{pde}\left(\mathcal{L}_{f_1}+\mathcal{L}_{f_2}\right)
\\
&\quad
+
w_{boundary}\mathcal{L}_{bc}
+
w_{arrival}\mathcal{L}_{arrival}
+
\mathcal{L}_{reg}.
\end{align}

where $w_{data}$, $w_{trace}$, $w_{pde}$, $w_{boundary}$, and $w_{arrival}$ are scalar weights controlling the relative influence of each term, and $\mathcal{L}_{reg}$ denotes the neural-network weight regularization term.

\vspace{0.5em}

The role of this combined objective is to balance observation fitting and physical consistency \citep{cuomo2022scientific}:
\begin{itemize}
    \item $\mathcal{L}_{p}$ and $\mathcal{L}_{u}$ ensure agreement with sensor measurements,
    \item $\mathcal{L}_{trace}$ improves waveform-shape matching,
    \item $\mathcal{L}_{arrival}$ emphasizes travel-time consistency and improves sound-speed recovery,
    \item $\mathcal{L}_{f_1}$ and $\mathcal{L}_{f_2}$ enforce the governing equations inside the domain, and
    \item $\mathcal{L}_{bc}$ enforces physically consistent outgoing-wave behavior at the boundaries.
\end{itemize}

A two-stage training strategy is used in the implemented code. In the first stage, only the early-time portion of the dataset is emphasized, and the weights are chosen to prioritize data fitting, waveform alignment, and arrival-time matching:

\begin{align}
w_{data} &= 3.0, \\
w_{trace} &= 2.0, \\
w_{arrival} &= 1.0, \\
w_{pde} &= 0.05, \\
w_{boundary} &= 0.05.
\end{align}

This first stage is motivated by the fact that early wave arrivals carry strong information about the sound speed. Therefore, the network is first encouraged to learn the dominant signal shape and propagation timing before being forced to satisfy the full physics more strongly.

\vspace{0.5em}

In the second stage, the weights are shifted to increase the importance of PDE consistency and boundary enforcement over the full time interval:
\begin{align}
w_{data} &= 2.0, \\
w_{trace} &= 0.5, \\
w_{arrival} &= 0.1, \\
w_{pde} &= 1.0, \\
w_{boundary} &= 0.5.
\end{align}

This stage acts as a physics-refinement phase. Once the wave timing and rough waveform shape have already been aligned, the optimizer can focus on producing a solution that is globally consistent with the linearized Euler equations.

\vspace{0.5em}

The minimization of $\mathcal{L}_{total}$ is carried out in two optimizer phases. First, Adam is used with separate optimizers for the network parameters and the slowness parameter. The learning rate for the inverse parameter is scaled more aggressively than that of the network, which helps the scalar physical parameter converge more effectively. Gradient clipping is also used to improve numerical stability. After Adam training, an optional L-BFGS-B refinement is performed when the trace mismatch has fallen below a prescribed threshold. This hybrid optimization strategy is widely effective in PINNs because Adam provides robust coarse optimization, while L-BFGS can improve final convergence in a smoother local basin.

\vspace{0.5em}

Therefore, the final reconstructed solution is obtained by jointly minimizing the total loss with respect to:
\begin{equation}
\begin{aligned}
\text{(i)}\;&\text{the network parameters } \theta, \\
\text{(ii)}\;&\text{the latent scalar } a \text{ defining } c.
\end{aligned}
\end{equation}

Once the optimal pair $(\theta^{*},a^{*})$ is obtained, the reconstructed fields are
\begin{equation}
\hat{p}(x,t)=\mathcal{N}_{\theta^{*}}^{(1)}(x,t),
\qquad
\hat{u}(x,t)=\mathcal{N}_{\theta^{*}}^{(2)}(x,t),
\end{equation}
and the recovered sound speed is
\begin{equation}
c^{*}=c(a^{*}).
\end{equation}
The density perturbation field is finally reconstructed using
\begin{equation}
\hat{\rho}'(x,t)=\frac{\hat{p}(x,t)}{(c^{*})^2}.
\end{equation}

In this way, the proposed PINN formulation does not merely estimate a single scalar parameter. It simultaneously recovers the full space--time acoustic field in a manner that remains consistent with the observations, the governing equations, and the expected traveling-wave behavior at the boundaries.
\section{Numerical Implementation}

\subsection{Nondimensionalization}

\vspace{0.5em}

To improve numerical conditioning and training stability, the inverse acoustic problem is solved in nondimensional form. This step is important because the variables appearing in the governing equations have different physical magnitudes and units. If the problem is trained directly in dimensional form, the optimizer may become biased toward terms with larger numerical scales, which can slow convergence and make loss balancing more difficult. For this reason, the implementation rescales the spatial coordinate, time, pressure, particle velocity, density, and sound speed using reference quantities defined from the physical setup.

\vspace{0.5em}

The reference scales used in the code are
\begin{equation}
x_{\mathrm{ref}} = L_{\mathrm{dim}},
\qquad
c_{\mathrm{ref}} = 343.0,
\qquad
t_{\mathrm{ref}} = \frac{x_{\mathrm{ref}}}{c_{\mathrm{ref}}},
\end{equation}
\begin{equation}
p_{\mathrm{ref}} = 1.0,
\qquad
u_{\mathrm{ref}} = \frac{p_{\mathrm{ref}}}{\rho_{0,\mathrm{dim}}\,c_{\mathrm{ref}}},
\qquad
\rho_{\mathrm{ref}} = \rho_{0,\mathrm{dim}}.
\end{equation}

Using these scales, the nondimensional variables are introduced as
\begin{equation}
\begin{split}
x &= \frac{x_{\mathrm{dim}}}{x_{\mathrm{ref}}},
\qquad
t = \frac{t_{\mathrm{dim}}}{t_{\mathrm{ref}}},
\qquad
p = \frac{p_{\mathrm{dim}}}{p_{\mathrm{ref}}}, \\
u &= \frac{u_{\mathrm{dim}}}{u_{\mathrm{ref}}}.
\end{split}
\end{equation}

\begin{equation}
\begin{split}
\rho' &= \frac{\rho'_{\mathrm{dim}}}{\rho_{\mathrm{ref}}},
\qquad
c = \frac{c_{\mathrm{dim}}}{c_{\mathrm{ref}}}.
\end{split}
\end{equation}

With the chosen reference density,
\begin{equation}
\rho_0 = \frac{\rho_{0,\mathrm{dim}}}{\rho_{\mathrm{ref}}} = 1,
\end{equation}
so the nondimensional background density becomes unity. This simplifies the governing equations and keeps the magnitudes of residual physics well-scaled during training \citep{wang2022and}.

\vspace{0.5em}

The nondimensional domain length and final time used in the notebook are
\begin{equation}
L = \frac{L_{\mathrm{dim}}}{x_{\mathrm{ref}}} = 1,
\qquad
T = \frac{T_{\mathrm{dim}}}{t_{\mathrm{ref}}},
\end{equation}
where the dimensional parameters are
\begin{equation}
L_{\mathrm{dim}} = 1.0~\mathrm{m},
\qquad
T_{\mathrm{dim}} = 0.006~\mathrm{s}.
\end{equation}

The source waveform is also expressed in nondimensional time. For the Ricker wavelet, the code defines
\begin{equation}
f_0 = f_{0,\mathrm{dim}}\,t_{\mathrm{ref}},
\qquad
t_0 = \alpha_t\,T,
\end{equation}
where $f_{0,\mathrm{dim}}=1000~\mathrm{Hz}$ and $\alpha_t = 0.15$. Therefore, the source pulse remains consistent with the nondimensional time coordinate used by the PINN.

\vspace{0.5em}

Under this scaling, the one-dimensional linearized acoustic equations retain the same structure:
\begin{equation}
\frac{\partial p}{\partial t} + \rho_0 c^2 \frac{\partial u}{\partial x} = 0,
\qquad
\frac{\partial u}{\partial t} + \frac{1}{\rho_0}\frac{\partial p}{\partial x} = 0.
\end{equation}
Because the variables are now of comparable numerical magnitude, the optimizer can update the network and inverse parameter more effectively.

\vspace{0.5em}

This nondimensionalization is used throughout the numerical implementation, including the generation of synthetic truth data, sparse sensor extraction, collocation-point sampling, PINN training, and final field reconstruction. After optimization, the recovered sound speed is mapped back to dimensional units through
\begin{equation}
c_{\mathrm{dim}} = c_{\mathrm{ref}}\,c.
\end{equation}

\subsection{Collocation and Boundary Sampling}

\vspace{0.5em}

The PINN requires not only sparse sensor measurements, but also a set of interior and boundary points where the governing equations and boundary conditions are enforced. These points are not obtained from a structured numerical mesh in the usual finite difference or finite element sense. Instead, they are sampled directly in the continuous spatio-temporal domain, which is one of the defining features of physics-informed neural networks.

\vspace{0.5em}

In the code, the interior collocation points are sampled uniformly at random over the full nondimensional domain:
\begin{equation}
x_f^{(i)} \sim \mathcal{U}(0,L),
\qquad
t_f^{(i)} \sim \mathcal{U}(0,T),
\qquad
i=1,\dots,N_{\mathrm{colloc}}.
\end{equation}
The total number of interior collocation points is
\begin{equation}
N_{\mathrm{colloc}} = 12000.
\end{equation}

At these points, the PDE residuals
\begin{equation}
f_1(x,t) = \frac{\partial \hat{p}}{\partial t} + \rho_0 c^2 \frac{\partial \hat{u}}{\partial x},
\qquad
f_2(x,t) = \frac{\partial \hat{u}}{\partial t} + \frac{1}{\rho_0}\frac{\partial \hat{p}}{\partial x},
\end{equation}
are evaluated through automatic differentiation \citep{lu2021deepxde}. The purpose of this sampling is to force the network to satisfy the governing equations throughout the full interior of the domain, not only at observed sensor locations.

\vspace{0.5em}

Boundary points are sampled independently at the left and right boundaries:
\begin{equation}
x_{b0}^{(i)} = 0,
\qquad
t_{b0}^{(i)} \sim \mathcal{U}(0,T),
\qquad
i=1,\dots,N_{\mathrm{boundary}},
\end{equation}
\begin{equation}
x_{bL}^{(i)} = L,
\qquad
t_{bL}^{(i)} \sim \mathcal{U}(0,T),
\qquad
i=1,\dots,N_{\mathrm{boundary}},
\end{equation}
with
\begin{equation}
N_{\mathrm{boundary}} = 1000.
\end{equation}

The boundary loss is then imposed at these sampled points using the outgoing-wave impedance condition
\begin{equation}
\hat{u} = \frac{\hat{p}}{\rho_0 c}.
\end{equation}

This random sampling strategy is used instead of a fixed full-grid residual evaluation for two main reasons. First, it reduces computational cost, because the residual does not need to be enforced at every point of the reference grid. Second, it acts as a stochastic regularization mechanism, which often improves optimization in PINNs by avoiding excessive dependence on a single deterministic training set.

\vspace{0.5em}

The sparse sensor data are handled separately from the collocation points. Pressure and velocity observations are extracted from the analytical solution at five sensor locations:
\begin{equation}
x_s = \{0.10,\;0.30,\;0.50,\;0.70,\;0.90\}.
\end{equation}
At each sensor, the full temporal signal is retained, and the resulting data are flattened into training vectors for the supervised portion of the loss. Thus, three distinct point sets are used in the implementation:
\begin{enumerate}
    \item sensor points for data fitting,
    \item interior collocation points for PDE enforcement, and
    \item boundary points for impedance-condition enforcement.
\end{enumerate}

This separation is methodologically useful because each set serves a different role in the inverse problem. Sensor points encode observations, collocation points encode the governing equations, and boundary points encode the propagation behavior at the domain edges \citep{xu2025sparse}.

\subsection{Two-Stage Training Strategy}

\vspace{0.5em}

A two-stage curriculum strategy is employed in the notebook to improve convergence of the inverse problem. This design choice is important because estimating the sound speed from sparse wave measurements is more difficult than fitting a direct forward solution. If all loss terms are imposed with full strength from the beginning of training, the optimizer may struggle to balance the competing requirements of waveform fitting, arrival-time matching, and PDE satisfaction. To address this, the training is divided into an early stage and a refinement stage.

\vspace{0.5em}

In Stage 1, only the early-time portion of the data and physics points is used. The temporal cutoff is defined as
\begin{equation}
t_{\mathrm{cut}} = \gamma T,
\qquad
\gamma = 0.70.
\end{equation}
Thus, all sensor, collocation, and boundary samples satisfying
\begin{equation}
t \le t_{\mathrm{cut}}
\end{equation}
are retained in the early training pack. The motivation for this choice is that the early portion of the signal carries the clearest travel-time information, which is highly informative for recovering the sound speed. During this stage, the network is encouraged to align the main waveform and arrival behavior before being asked to satisfy the full physics strongly over the entire time window.

\vspace{0.5em}

The Stage 1 loss weights used in the code are
\begin{align}
w_{\mathrm{data}}^{(1)} &= 3.0, \\
w_{\mathrm{trace}}^{(1)} &= 2.0, \\
w_{\mathrm{arrival}}^{(1)} &= 1.0, \\
w_{\mathrm{pde}}^{(1)} &= 0.05, \\
w_{\mathrm{boundary}}^{(1)} &= 0.05.
\end{align}

These values show that Stage 1 emphasizes sensor fitting, waveform-shape agreement, and arrival-time consistency, while PDE and boundary losses are intentionally kept weak \citep{wang2021understanding}.

\vspace{0.5em}

After the first
\begin{equation}
N_{\mathrm{stage1}} = 1200
\end{equation}
epochs, training transitions to Stage 2. In this second stage, the full dataset over the complete time interval is used, and the loss weights are changed to
\begin{align}
w_{\mathrm{data}}^{(2)} &= 2.0, \\
w_{\mathrm{trace}}^{(2)} &= 0.5, \\
w_{\mathrm{arrival}}^{(2)} &= 0.1, \\
w_{\mathrm{pde}}^{(2)} &= 1.0, \\
w_{\mathrm{boundary}}^{(2)} &= 0.5.
\end{align}

The logic behind these weights is that once the network has learned the dominant propagation timing and signal shape, the training focus can shift toward stronger global physics enforcement. In other words, Stage 1 provides a good inverse initialization, while Stage 2 performs physics-based refinement.

\vspace{0.5em}

This curriculum is particularly useful in the present problem because the unknown sound speed affects the solution globally through wave travel time. Early alignment of the major pulse reduces the risk that the optimizer becomes trapped in a poor local minimum. Once a reasonable propagation speed has been identified, the network can more effectively satisfy the PDE residuals and boundary constraints over the entire domain.

\vspace{0.5em}

Therefore, the two-stage strategy is not merely a heuristic training trick. It reflects the physical structure of the inverse problem: first identify the dominant propagation behavior, then refine the full field under stronger equation-based constraints.

\subsection{Adam Optimizer and Learning-Rate Scheduling}

The first optimization phase in the notebook is performed using the Adam optimizer. Adam is chosen because it is robust for high-dimensional nonlinear optimization and works well in the early training phase of PINNs, where gradients may be noisy and the parameter landscape may be highly nonconvex.

\vspace{0.5em}

A notable feature of the implementation is that the neural-network parameters and the inverse parameter are not optimized with a single shared optimizer. Instead, separate Adam optimizers are used:
\begin{enumerate}
    \item one optimizer for the network weights and biases, and
    \item one optimizer for the scalar latent variable controlling the bounded slowness.
\end{enumerate}

Let $\theta$ denote the network parameters and $a$ denote the unconstrained scalar used in the bounded slowness transform. The optimization problem is therefore carried out over the pair
\begin{equation}
(\theta,a).
\end{equation}

The base Adam learning rate in the code is
\begin{equation}
\eta_0 = 10^{-3}.
\end{equation}
For the network parameters, the learning rate is scheduled using exponential decay:
\begin{equation}
\eta_{\theta}(k)
=
\eta_0 \, \delta^{k/K_d},
\end{equation}
where the implementation uses
\begin{equation}
\delta = 0.8,
\qquad
K_d = 2000.
\end{equation}
In TensorFlow, this is realized through an \texttt{ExponentialDecay} schedule.

\vspace{0.5em}

For the inverse parameter, the initial learning rate is scaled by a factor
\begin{equation}
\alpha_{\mathrm{param}} = 25,
\end{equation}
so that
\begin{equation}
\eta_{a,0} = \alpha_{\mathrm{param}} \eta_0 = 2.5\times 10^{-2}.
\end{equation}
The same exponential decay structure is then applied to this parameter optimizer.

\vspace{0.5em}

This larger learning rate for the inverse parameter is used because the sound-speed estimate is represented by only a single scalar variable. If the same small learning rate as the full network were used, the scalar physical parameter could evolve too slowly relative to the neural-network weights, which would delay convergence of the inverse identification \citep{li2022dynamic,braga2021self}. By accelerating the scalar update, the training allows the propagation speed to adjust more rapidly during the early optimization phase.

\vspace{0.5em}

During each Adam iteration, the total loss is differentiated with respect to both parameter sets. The gradients of the network variables and the slowness parameter are then clipped by norm:
\begin{equation}
\|\nabla\| \le 5.0.
\end{equation}
Gradient clipping is included to stabilize training and prevent large updates from causing divergence, especially when the PDE and arrival losses interact strongly.

\vspace{0.5em}

The total number of Adam epochs is
\begin{equation}
N_{\mathrm{Adam}} = 3000.
\end{equation}
During training, the code records the total loss, individual loss components, the recovered sound speed in dimensional units, and the active stage number. This history is later used for monitoring convergence and deciding whether to activate the second optimization phase.

\vspace{0.5em}

Adam is used first because it is effective at coarse exploration of the solution landscape. In a PINN inverse problem, this initial phase is important for moving the solution toward a physically meaningful basin before any second-order refinement is attempted.

\subsection{L-BFGS Refinement}

After Adam training, the notebook optionally applies a second optimization phase based on the limited-memory Broyden--Fletcher--Goldfarb--Shanno method with bound handling, denoted L-BFGS-B. This stage is used for local refinement once the solution obtained by Adam is already sufficiently close to the desired inverse solution.

\vspace{0.5em}

L-BFGS-B is not launched unconditionally. Instead, the code uses a gate based on the final trace-correlation loss from Adam. Let the final Adam trace loss be
\begin{equation}
\mathcal{L}_{\mathrm{trace}}^{\mathrm{Adam,final}}.
\end{equation}
L-BFGS-B is applied only if
\begin{equation}
\mathcal{L}_{\mathrm{trace}}^{\mathrm{Adam,final}} < 0.15.
\end{equation}
If this condition is not satisfied, the algorithm skips the second stage. This gate is practical because L-BFGS-B is most effective when the solution is already in a reasonably smooth local basin \citep{bischof2025multi}. If waveform matching is still poor, second-order refinement is unlikely to be beneficial.

\vspace{0.5em}

To run L-BFGS-B, all trainable variables are flattened into a single vector:
\begin{equation}
\mathbf{w}
=
\mathrm{vec}\left(\theta,a\right).
\end{equation}
A loss-and-gradient function is then defined that:
\begin{enumerate}
    \item maps the flattened vector back to the model variables,
    \item evaluates the total Stage 2 loss on the full dataset,
    \item computes gradients with respect to all trainable variables, and
    \item returns both the scalar loss and the flattened gradient vector.
\end{enumerate}

The L-BFGS-B phase therefore solves
\begin{equation}
\mathbf{w}^{*}
=
\operatorname*{arg\,min}_{\mathbf{w}}
\mathcal{L}_{\mathrm{total}}(\mathbf{w}),
\end{equation}
using the Stage 2 loss definition over the full spatio-temporal training pack.

\vspace{0.5em}

The numerical settings used in the code are
\begin{align}
N_{\mathrm{L\text{-}BFGS}} &= 700, \\
\mathrm{maxcor} &= 50, \\
\mathrm{ftol} &= 10^{-12}, \\
\mathrm{gtol} &= 10^{-8}.
\end{align}

These strict tolerances indicate that the second-stage optimizer is intended as a precise local minimizer rather than a coarse exploratory search method.

\vspace{0.5em}

The reason for using L-BFGS-B after Adam is that many PINN problems benefit from a hybrid optimization strategy \citep{rathore2024challenges}. Adam is effective for navigating the early nonlinear training landscape, while L-BFGS-B often yields a sharper final reduction in loss once the solution has been brought near the optimum. In the present inverse acoustic problem, this refinement can improve both field reconstruction and sound-speed estimation, provided that the preceding Adam phase has already achieved acceptable waveform alignment.

\subsection{Performance Metrics}

\vspace{0.5em}

After training, the learned PINN is evaluated on the full space--time grid to assess the quality of the recovered solution. The network is queried at all grid points
\begin{equation}
\{(x_i,t_n)\},
\end{equation}
and the predicted pressure and velocity fields are assembled as
\begin{equation}
\hat{P}_{n,i} = \hat{p}(x_i,t_n),
\qquad
\hat{U}_{n,i} = \hat{u}(x_i,t_n).
\end{equation}

The recovered nondimensional sound speed is denoted by
\begin{equation}
c^{*},
\end{equation}
and the corresponding dimensional value is obtained through
\begin{equation}
c_{\mathrm{dim}}^{*} = c_{\mathrm{ref}}\,c^{*}.
\end{equation}

Once the pressure field and sound speed are known, the density-perturbation field is reconstructed using
\begin{equation}
\hat{\rho}'(x,t) = \frac{\hat{p}(x,t)}{(c^{*})^2}.
\end{equation}

The notebook evaluates three field-reconstruction errors using the relative $L_2$ norm:
\begin{equation}
\varepsilon_p
=
\frac{\left\|\hat{P}-P^{\mathrm{true}}\right\|_2}
{\left\|P^{\mathrm{true}}\right\|_2 + 10^{-12}},
\end{equation}
\begin{equation}
\varepsilon_u
=
\frac{\left\|\hat{U}-U^{\mathrm{true}}\right\|_2}
{\left\|U^{\mathrm{true}}\right\|_2 + 10^{-12}},
\end{equation}
\begin{equation}
\varepsilon_{\rho}
=
\frac{\left\|\hat{\rho}'-\rho'^{\mathrm{true}}\right\|_2}
{\left\|\rho'^{\mathrm{true}}\right\|_2 + 10^{-12}}.
\end{equation}

These metrics measure the relative discrepancy between the PINN reconstruction and the analytical reference solution for pressure, velocity, and density perturbation, respectively.

\vspace{0.5em}

For the inverse parameter itself, the notebook reports both absolute and relative sound-speed error:
\begin{equation}
e_c^{\mathrm{abs}}
=
\left|c_{\mathrm{dim}}^{*} - c_{\mathrm{true,dim}}\right|,
\end{equation}
\begin{equation}
e_c^{\mathrm{rel}}
=
100
\frac{\left|c_{\mathrm{dim}}^{*} - c_{\mathrm{true,dim}}\right|}
{c_{\mathrm{true,dim}}}.
\end{equation}

These metrics are used because the goal of the method is twofold:
\begin{enumerate}
    \item accurate recovery of the scalar propagation parameter, and
    \item accurate reconstruction of the full acoustic field.
\end{enumerate}
A good inverse solution should therefore perform well in both categories.

\vspace{0.5em}

In addition to the final scalar metrics, the implementation also records training histories of the total loss, trace loss, residual losses, boundary loss, arrival-time loss, and sound-speed evolution. These histories are useful for diagnosing whether the solution converges smoothly, whether the two-stage strategy is working as intended, and whether the optimizer reaches a physically meaningful result.

\vspace{0.5em}

Thus, the numerical performance of the proposed PINN framework is evaluated not only by the final recovered sound speed, but also by the quality of the reconstructed pressure, velocity, and density fields over the entire computational domain.

\vspace{0.5em}

\section{Results and Discussion}

\vspace{0.5em}

This section presents the numerical results obtained using the proposed inverse acoustic PINN framework. The model was trained using sparse pressure and particle-velocity measurements collected at five sensor locations, together with the governing-equation residuals, arrival-time mismatch, trace-correlation loss, and boundary-condition loss. The synthetic reference data were generated using a true dimensional sound speed of
\begin{equation}
c_{\mathrm{true}} = 343.0~\mathrm{m/s}.
\end{equation}
For the baseline case, the inverse model was initialized with a substantially lower value of
\begin{equation}
c_0 = 75.0~\mathrm{m/s},
\end{equation}
which provides a challenging test of whether the proposed formulation can recover the correct propagation speed from a poor initial estimate.

\vspace{0.5em}

\begin{figure*}[t]
    \centering
    \includegraphics[width=\textwidth]{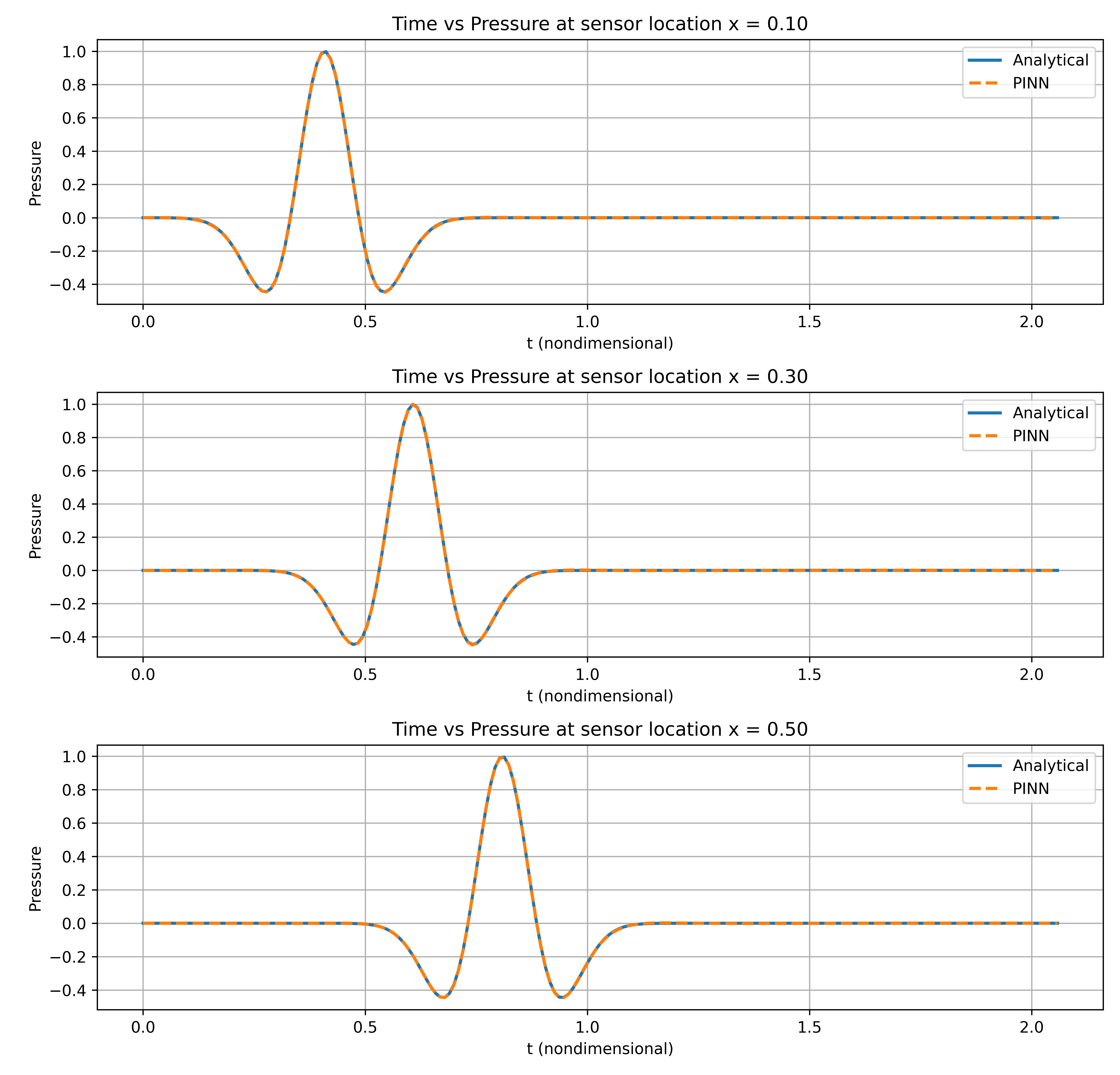}
    \caption{Comparison of analytical and PINN-predicted pressure time histories at representative sensor locations $x=0.10$, $x=0.30$, and $x=0.50$. The inverse PINN accurately reproduces the arrival time, waveform shape, and peak pressure amplitude of the propagating acoustic pulse throughout the computational domain.}
    \label{fig:pressure_time_history}
\end{figure*}

Figure~\ref{fig:pressure_time_history} compares the analytical pressure traces with the pressure signals reconstructed by the inverse PINN at three representative sensor locations. The predicted signals show excellent agreement with the analytical solution over the full temporal domain. In particular, the PINN accurately captures the propagation of the Ricker-wavelet pulse, including the leading and trailing negative pressure lobes, the central positive pressure peak, and the temporal delay of the waveform as it travels through the domain.

\vspace{0.5em}

At the upstream sensor location ($x=0.10$), the reconstructed pressure trace closely matches the analytical solution in both arrival time and peak amplitude. At the intermediate sensor location ($x=0.30$), the model correctly captures the delayed arrival of the acoustic pulse due to wave propagation. A similar agreement is observed at the downstream location ($x=0.50$), where the pulse reaches the sensor at a later time while preserving the correct waveform shape. This accurate reproduction of the temporal shift across sensor locations is important because the arrival time of the wave is directly controlled by the sound speed being inferred \citep{tam1993dispersion}.

\vspace{0.5em}

The close agreement between the analytical and predicted traces indicates that the arrival-time and trace-correlation loss terms effectively guide the network toward physically consistent wave propagation. Although the baseline model was initialized with a sound-speed value more than four times smaller than the true value, the inverse PINN was able to recover a solution that matches the observed pressure traces with high accuracy. This result demonstrates that the proposed multi-objective loss function can extract the unknown acoustic parameter from sparse measurements while maintaining consistency with the linearized Euler equations.

\vspace{0.5em}

Overall, the pressure time-history comparisons show that the inverse PINN reconstructs both the temporal and spatial characteristics of the acoustic field accurately. The agreement across multiple sensor locations confirms that the learned sound speed represents the global wave propagation behavior in the domain, rather than merely fitting the measured traces locally.
```

\vspace{0.5em}

\begin{figure*}[t]
    \centering
    
    \includegraphics[width=\textwidth]{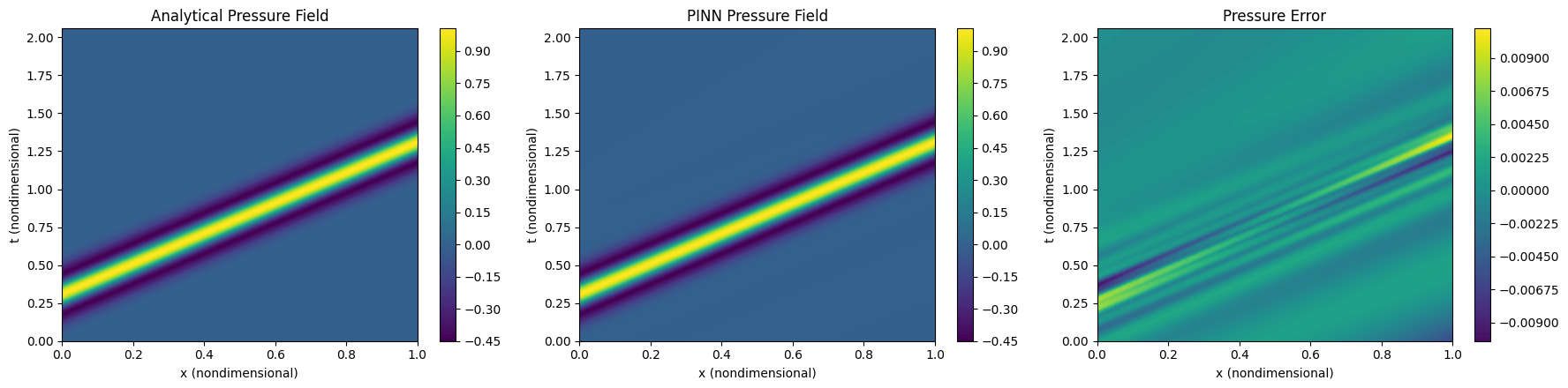}
    
    \vspace{0.8em}
    
    \includegraphics[width=\textwidth]{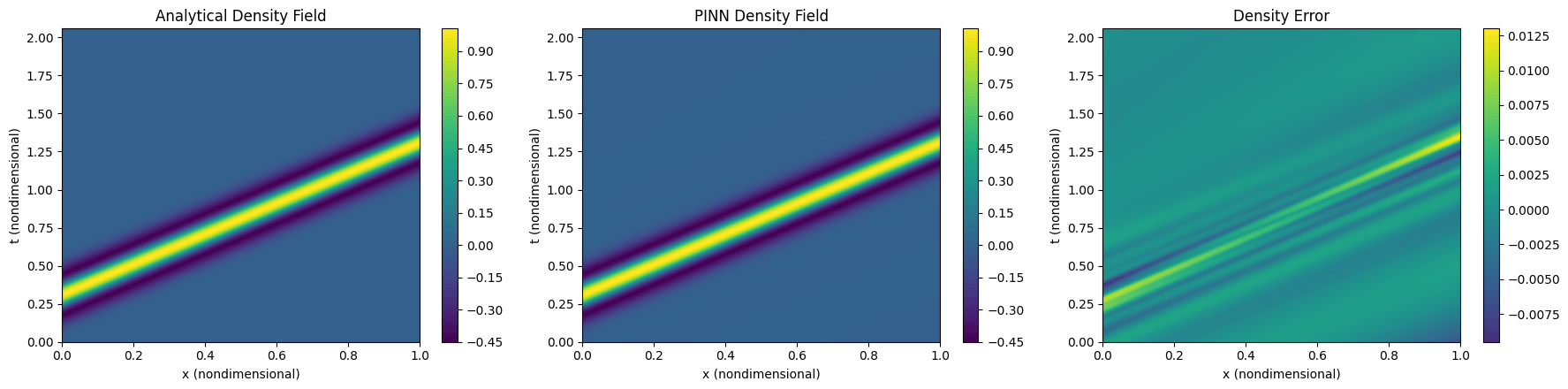}
    
    \vspace{0.8em}
    
    \includegraphics[width=\textwidth]{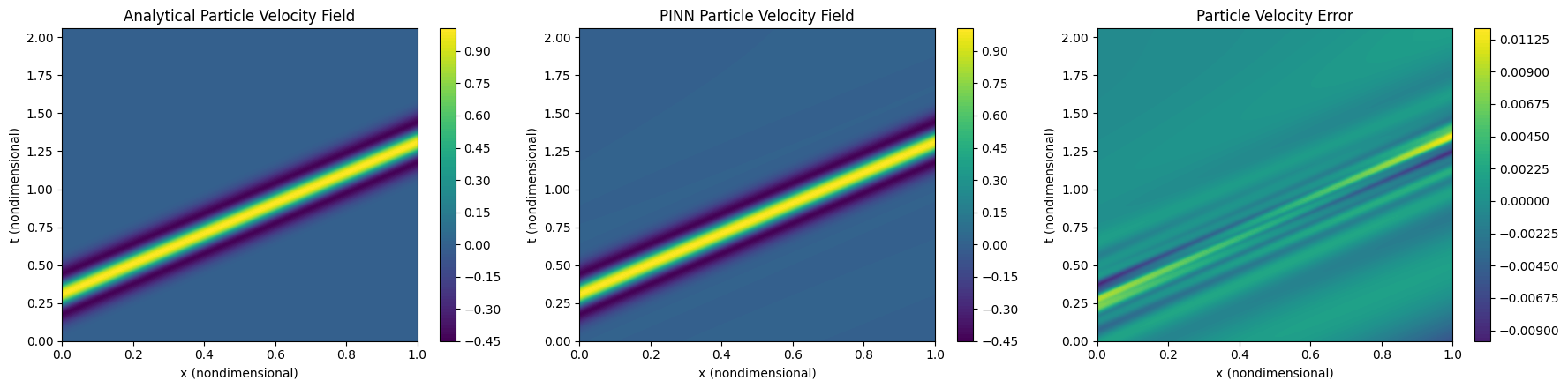}
    
    \caption{
    Comparison between analytical and PINN-predicted solutions for the nondimensional acoustic field variables. 
    Top: pressure field comparison and pressure error distribution. 
    Middle: density field comparison and density error distribution. 
    Bottom: particle velocity field comparison and particle velocity error distribution.
    }
    
    \label{fig:combined_fields}
\end{figure*}

\vspace{0.5em}

```latex
\vspace{0.5em}

During the Adam optimization phase, the inverse parameter was progressively corrected from the poor initial estimate toward the physically expected sound speed. By the end of the Adam stage, the recovered sound speed had reached
\begin{equation}
c_{\mathrm{Adam}} = 342.437~\mathrm{m/s}.
\end{equation}
This shows that the first stage of training was able to recover the dominant wave-travel-time behavior from sparse pressure and velocity measurements. Since the final trace-correlation loss after Adam was below the prescribed threshold, the L-BFGS-B refinement stage was activated. After this local refinement step, the final recovered sound speed was
\begin{equation}
c^{*} = 342.502075~\mathrm{m/s}.
\end{equation}

\vspace{0.5em}

For the baseline case initialized at $c_0=75.0~\mathrm{m/s}$, the final inverse-estimation performance was
\begin{equation}
c_{\mathrm{true}} = 343.000000~\mathrm{m/s},
\end{equation}
\begin{equation}
c^{*} = 342.502075~\mathrm{m/s},
\end{equation}
\begin{equation}
e_c^{\mathrm{abs}} = 0.497925~\mathrm{m/s},
\end{equation}
and
\begin{equation}
e_c^{\mathrm{rel}} = 0.1452\%.
\end{equation}
These values indicate that the proposed inverse PINN accurately recovered the unknown sound speed despite starting from an initial value that was substantially lower than the true acoustic propagation speed.

\vspace{0.5em}

In addition to estimating the scalar sound-speed parameter, the PINN also reconstructed the full spatio-temporal pressure, particle-velocity, and density-perturbation fields. For the same baseline case, the final relative $L_2$ reconstruction errors were
\begin{equation}
\varepsilon_p = 7.140563\times 10^{-3},
\end{equation}
\begin{equation}
\varepsilon_u = 7.263146\times 10^{-3},
\end{equation}
and
\begin{equation}
\varepsilon_{\rho} = 7.626944\times 10^{-3}.
\end{equation}
The comparable magnitudes of these errors show that the reconstructed acoustic variables remain physically consistent with one another and agree well with the analytical reference solution.

\vspace{0.5em}

To further evaluate robustness with respect to initialization, additional training cases were performed using different initial guesses for the sound speed while keeping the true value fixed at
\begin{equation}
c_{\mathrm{true}} = 343.0~\mathrm{m/s}.
\end{equation}
This sensitivity study assesses whether the inverse PINN can recover the correct propagation speed only from the baseline initialization, or whether the method remains stable over a wider range of initial guesses. The results are summarized in Table~\ref{tab:init_sensitivity}.
```

\begin{table*}[htbp]
\centering
\caption{Sensitivity of the inverse PINN to different initial sound-speed guesses. The true sound speed is $c_{\mathrm{true}}=343~\mathrm{m/s}$ for all cases.}
\label{tab:init_sensitivity}
\begin{tabular}{ccccccc}
\hline
Initial guess $c_0$ 
& Recovered $c^{*}$ 
& Absolute error 
& Relative error 
& $\varepsilon_p$ 
& $\varepsilon_u$ 
& $\varepsilon_{\rho}$ \\
(m/s) & (m/s) & (m/s) & (\%) & -- & -- & -- \\
\hline
10  & 341.323364 & 1.676636 & 0.4888 & $1.170395\times10^{-1}$ & $1.135177\times10^{-1}$ & $1.112907\times10^{-1}$ \\
25  & 342.601685 & 0.398315 & 0.1161 & $1.496455\times10^{-2}$ & $1.485031\times10^{-2}$ & $1.478345\times10^{-2}$ \\
50  & 342.726440 & 0.273560 & 0.0798 & $2.006403\times10^{-2}$ & $1.984000\times10^{-2}$ & $1.976963\times10^{-2}$ \\
75  & 342.502075 & 0.497925 & 0.1452 & $7.140563\times10^{-3}$ & $7.263146\times10^{-3}$ & $7.626944\times10^{-3}$ \\
108 & 342.846527 & 0.153473 & 0.0447 & $1.343347\times10^{-2}$ & $1.331971\times10^{-2}$ & $1.337751\times10^{-2}$ \\
180 & 342.912964 & 0.087036 & 0.0254 & $1.944870\times10^{-2}$ & $1.936144\times10^{-2}$ & $1.939830\times10^{-2}$ \\
240 & 342.921173 & 0.078827 & 0.0230 & $1.106486\times10^{-2}$ & $1.100710\times10^{-2}$ & $1.104180\times10^{-2}$ \\
300 & 342.953583 & 0.046417 & 0.0135 & $1.520969\times10^{-2}$ & $1.534532\times10^{-2}$ & $1.518908\times10^{-2}$ \\
330 & 342.964600 & 0.035400 & 0.0103 & $1.391975\times10^{-2}$ & $1.398503\times10^{-2}$ & $1.389405\times10^{-2}$ \\
\hline
\end{tabular}
\end{table*}

\vspace{0.5em}

The results in Table~\ref{tab:init_sensitivity} show that the proposed inverse PINN consistently recovers the sound speed with high accuracy across all tested initial guesses. Even for the most challenging initialization, $c_0=10~\mathrm{m/s}$, the final recovered value is $341.323364~\mathrm{m/s}$, corresponding to a relative error of only $0.4888\%$. As the initial guess moves closer to the true value, the recovered sound speed generally improves further, with relative errors below $0.05\%$ for $c_0 \geq 108~\mathrm{m/s}$. The smallest relative error is obtained for $c_0=330~\mathrm{m/s}$, where the final estimate is $342.964600~\mathrm{m/s}$ with a relative error of $0.0103\%$.

\vspace{0.5em}

The combination of bounded slowness parameterization, arrival-time mismatch, trace-correlation loss, sparse sensor supervision, and PDE residual enforcement provides a stable inverse-learning mechanism over a broad range of initialization conditions. The larger field errors observed for the $10~\mathrm{m/s}$ case suggest that extremely poor initializations can make full-field reconstruction more difficult, but the recovered sound speed remains close to the true value.

\begin{figure}[t]
    \centering
    \includegraphics[width=\columnwidth]{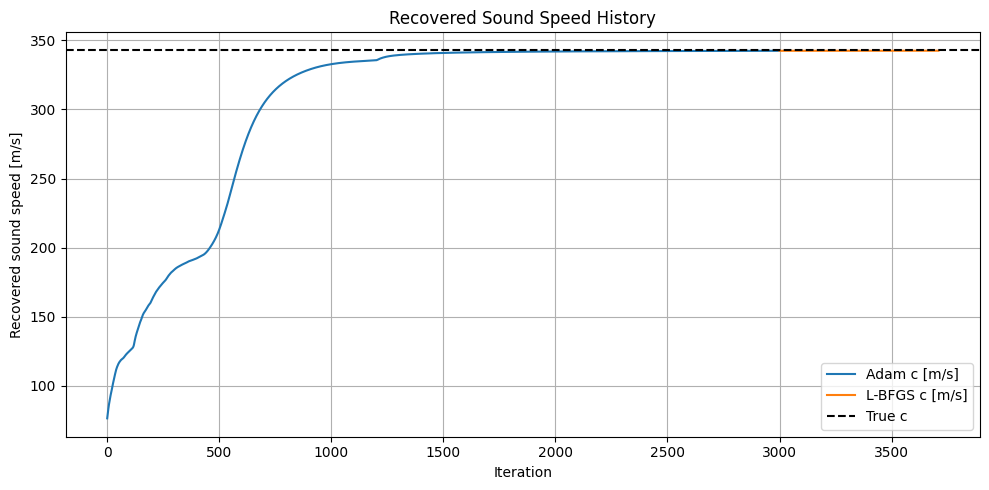}
    \caption{Recovered sound speed history during the optimization process, showing convergence of the predicted sound speed toward the true value using Adam and L-BFGS optimization stages.}
    \label{fig:sound_history}
\end{figure}

\vspace{0.5em}

\begin{figure}[t]
    \centering
    \includegraphics[width=\columnwidth]{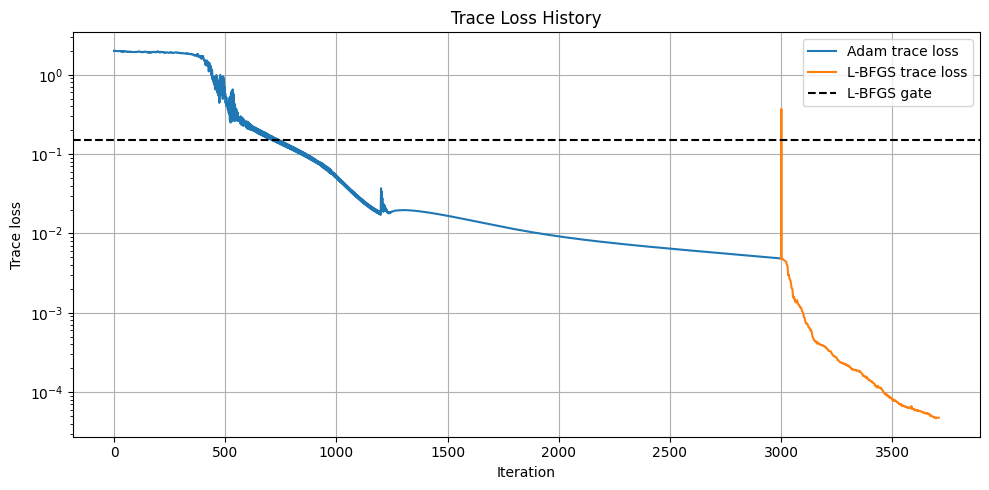}
    \caption{Trace loss history during training, showing the transition from the Adam optimizer to the L-BFGS optimization stage and the corresponding reduction in trace loss.}
    \label{fig:loss_history}
\end{figure}

\subsection{Estimated Sound Speed}

\vspace{0.5em}

The primary inverse target in this study is the sound speed. Since the wave travel time depends directly on $c$, accurate estimation of this parameter is essential for correct phase alignment, waveform propagation, and physically meaningful field reconstruction \citep{tam1993dispersion}. To evaluate the robustness of the inverse solver, the model was tested using multiple initial guesses for the sound speed while keeping the true value fixed at
\begin{equation}
c_{\mathrm{true}} = 343.0~\mathrm{m/s}.
\end{equation}

\vspace{0.5em}

The results show that the proposed inverse PINN consistently recovered values close to the true sound speed over a wide range of initializations. Even for challenging low-initialization cases, such as $c_0=10~\mathrm{m/s}$, $25~\mathrm{m/s}$, and $50~\mathrm{m/s}$, the recovered sound speeds remained close to $343~\mathrm{m/s}$. For the most difficult case, $c_0=10~\mathrm{m/s}$, the model recovered $c^{*}=341.323364~\mathrm{m/s}$, corresponding to a relative error of $0.4888\%$. This indicates that the formulation is not limited to small corrections around an already accurate initial value, but can also guide severely underestimated initial guesses toward the correct propagation regime.

\vspace{0.5em}

The baseline case initialized at $c_0=75.0~\mathrm{m/s}$ converged to
\begin{equation}
c^{*} = 342.502075~\mathrm{m/s},
\end{equation}
with an absolute error of
\begin{equation}
e_c^{\mathrm{abs}} = 0.497925~\mathrm{m/s},
\end{equation}
and a relative error of
\begin{equation}
e_c^{\mathrm{rel}} = 0.1452\%.
\end{equation}
This case demonstrates that the inverse solver successfully corrected a poor initial estimate through the combined use of sparse sensor data, arrival-time mismatch, trace-correlation loss, and physics-based regularization.

\vspace{0.5em}

For moderate and near-true initial guesses, the recovered sound-speed estimates became even more accurate. Initializations at $108~\mathrm{m/s}$, $180~\mathrm{m/s}$, $240~\mathrm{m/s}$, $300~\mathrm{m/s}$, and $330~\mathrm{m/s}$ all produced relative errors below $0.05\%$. The best case among the tested initializations was obtained for $c_0=330~\mathrm{m/s}$, where the final estimate was
\begin{equation}
c^{*} = 342.964600~\mathrm{m/s},
\end{equation}
with a relative error of only
\begin{equation}
e_c^{\mathrm{rel}} = 0.0103\%.
\end{equation}

\vspace{0.5em}

The sound-speed evolution during training further illustrates the role of the two-stage optimization strategy. During the early stage, the optimizer uses waveform shape and arrival-time information to correct the dominant propagation delay. After this initial alignment, the second stage increases the influence of the PDE and boundary losses, allowing the solution to satisfy the governing acoustic equations more strongly. This staged behavior is especially useful in inverse wave problems, where a poor initial sound speed can produce large phase and arrival-time mismatch.

\vspace{0.5em}

From a physical standpoint, accurate recovery of $c$ is significant because the sound speed enters the governing equations through the nonlinear term $c^2$ and also controls the arrival time at every sensor location. An inaccurate value of $c$ would produce visible mismatches in wave phase, travel time, and field amplitude. The consistently low relative errors across the tested initial guesses therefore indicate that the proposed combination of bounded slowness learning, pointwise sensor loss, arrival-time mismatch, trace-correlation loss, and PDE residual enforcement provides a reliable mechanism for inverse sound-speed identification.
```

\subsection{Pressure Reconstruction}

\begin{figure*}[t]
    \centering
    \includegraphics[width=\textwidth]{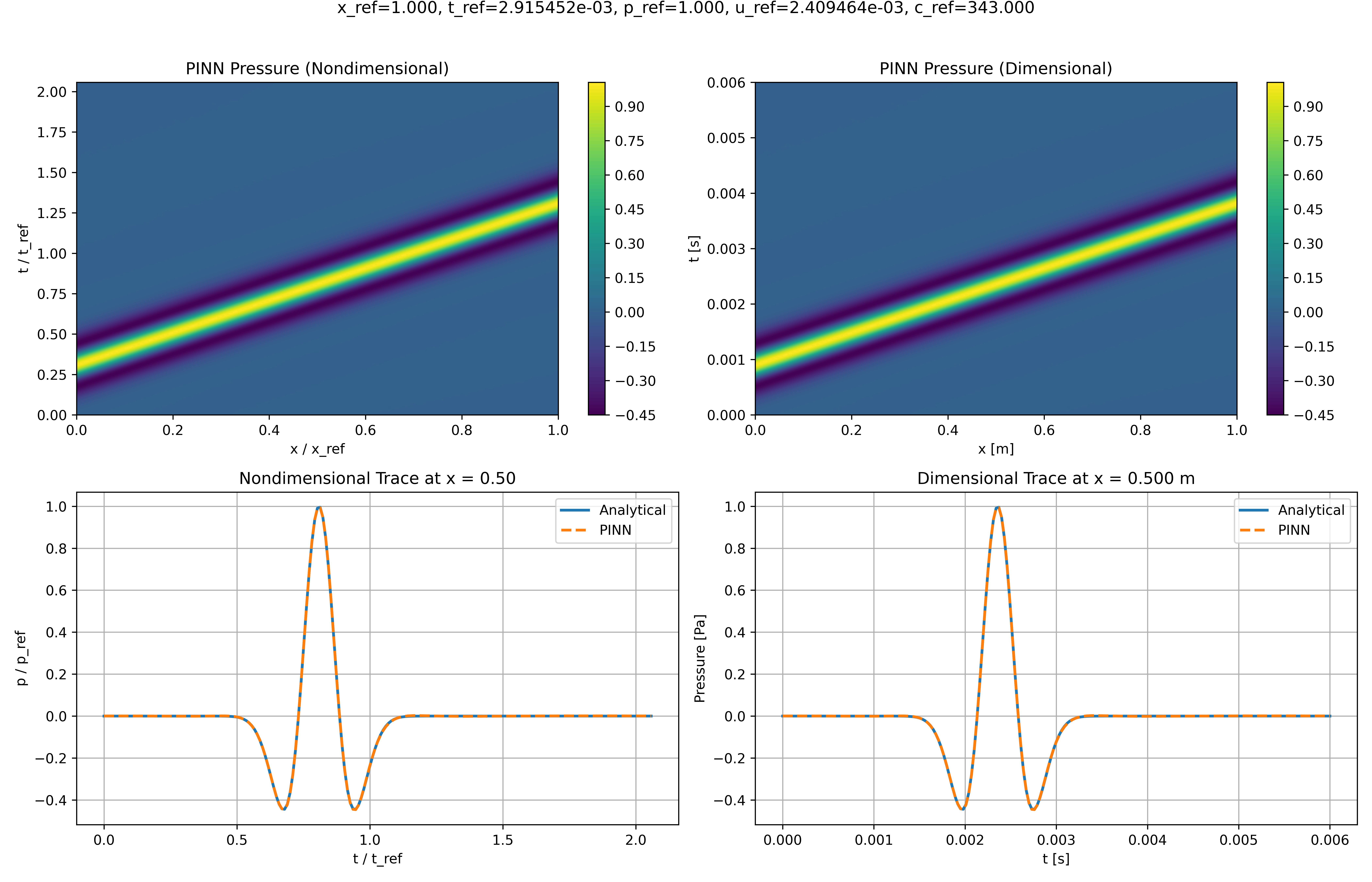}
    \caption{Pressure reconstruction obtained using the inverse acoustic PINN. The top row compares the reconstructed pressure field in nondimensional and dimensional coordinates, illustrating the propagation of the right-traveling Ricker-wavelet pulse. The bottom row shows pressure traces at $x=0.50$ m, comparing the analytical and PINN-predicted solutions in both nondimensional and dimensional forms. Excellent agreement is observed in wave amplitude, phase, and waveform shape.}
    \label{fig:pressure_reconstruction}
\end{figure*}

The reconstructed pressure field is a primary output of the proposed inverse acoustic PINN. Since pressure observations are available only at sparse sensor locations, the pressure solution is constrained directly by limited measurement data and indirectly by the governing linearized Euler equations, boundary-condition loss, arrival-time loss, and trace-correlation loss. This combination allows the model to reconstruct the pressure field over the full space--time domain rather than only interpolating between sensor measurements.

\vspace{0.5em}

For the baseline case, the final relative pressure reconstruction error is
\begin{equation}
\varepsilon_p = 7.140563\times 10^{-3}.
\end{equation}
This low error indicates strong agreement between the PINN-predicted pressure field and the analytical reference solution.

\vspace{0.5em}

Figure~\ref{fig:pressure_reconstruction} shows the reconstructed pressure field and representative pressure traces. The upper panels compare the PINN-predicted pressure field in nondimensional and dimensional coordinates. The reconstructed field accurately captures the right-traveling Ricker-wavelet pulse, including its spatial position, amplitude, and temporal evolution. The correct wavefront trajectory indicates that the learned solution is consistent with the recovered propagation speed.

\vspace{0.5em}

The lower panels show pressure traces at $x=0.50~\mathrm{m}$ in both nondimensional and dimensional forms. The analytical and PINN-predicted traces are nearly overlapping across the full signal duration. The model accurately reproduces the central positive pressure peak as well as the negative side lobes of the Ricker-wavelet profile. This agreement confirms that the network captures both amplitude and phase information in the pressure response.

\vspace{0.5em}

These results are important because the network is not trained using full-field pressure data. Instead, it receives only sparse pressure and particle-velocity measurements at selected sensor locations, while the governing physics is enforced through residual constraints. Therefore, the reconstruction shown in Figure~\ref{fig:pressure_reconstruction} demonstrates that the PINN can generalize from sparse observations and recover the complete pressure field throughout the computational domain \citep{damiano2025sound}.

\vspace{0.5em}

The pressure reconstruction also provides indirect validation of the recovered sound speed. If the estimated sound speed were inaccurate, the predicted wavefront would travel at an incorrect rate, causing visible phase shifts in the pressure field and the extracted temporal traces. The close agreement in waveform arrival time, phase, and amplitude therefore supports the physical consistency of the inferred sound speed.

\vspace{0.5em}

Finally, the quality of the reconstructed pressure signal demonstrates the benefit of including arrival-time and trace-correlation losses in addition to the standard pointwise data loss. While mean-squared-error loss penalizes local amplitude differences, the waveform-based losses encourage temporal alignment and signal-shape agreement. As a result, the model reconstructs both the local pressure traces and the global wave-propagation pattern accurately across the domain.
```

```latex
\subsection{Velocity Reconstruction}

The particle-velocity field is the second primary output of the proposed inverse acoustic PINN. Since the governing model is formulated in first-order pressure--velocity form, directly learning $u(x,t)$ is consistent with the structure of the linearized Euler equations. This avoids treating velocity as only a postprocessed variable and allows pressure and velocity to remain coupled throughout the training process.

\vspace{0.5em}

For the baseline case, the final relative $L_2$ error in the reconstructed velocity field is
\begin{equation}
\varepsilon_u = 7.263146\times 10^{-3}.
\end{equation}
This error is close to the corresponding pressure reconstruction error, indicating that the velocity field is recovered with comparable accuracy.

\vspace{0.5em}

The similarity between the pressure and velocity errors is physically significant. For a one-dimensional right-traveling acoustic wave, pressure and particle velocity are related through the acoustic impedance relation
\begin{equation}
u = \frac{p}{\rho_0 c}.
\end{equation}
Therefore, accurate recovery of both variables indicates that the PINN has learned the coupled acoustic response rather than fitting pressure and velocity independently. If one field were reconstructed accurately while the other showed large errors, it would suggest incomplete enforcement of the pressure--velocity coupling. The comparable error levels instead show that the learned solution remains consistent with the governing wave physics.

\vspace{0.5em}

The velocity reconstruction is also important from the perspective of inverse parameter identification. Although particle-velocity measurements can be more difficult to obtain experimentally than pressure measurements, they provide additional information about the dynamic state of the acoustic field. In this controlled synthetic validation, including both pressure and velocity observations helps constrain the inverse problem and supports accurate recovery of the sound speed and waveform structure.

\vspace{0.5em}

The plotted velocity comparisons show that the PINN-predicted velocity field follows the same right-traveling wave pattern as the analytical solution, with only small residual differences. This confirms that the pressure--velocity PINN formulation is not only mathematically appropriate for the linearized Euler system, but also effective for reconstructing the coupled acoustic field from sparse observations.

\vspace{0.5em}

```latex
\subsection{Density Reconstruction}

\vspace{0.5em}

In the present implementation, the density perturbation is not predicted directly by the neural network. Instead, it is reconstructed after training from the learned pressure field and the estimated sound speed using the linear isentropic relation,
\begin{equation}
\hat{\rho}'(x,t) = \frac{\hat{p}(x,t)}{(c^{*})^2}.
\end{equation}
Therefore, the accuracy of the density field depends on two quantities obtained from the inverse PINN:
\begin{enumerate}
    \item the reconstructed pressure field, and
    \item the recovered sound speed.
\end{enumerate}

For the baseline case, the final relative density reconstruction error is
\begin{equation}
\varepsilon_{\rho} = 7.626944\times 10^{-3}.
\end{equation}
This value is slightly larger than the corresponding pressure and velocity errors, but it remains of the same order of magnitude. This behavior is expected because density is computed as a derived quantity rather than as a direct network output. Any remaining error in the pressure reconstruction or in the estimated sound speed is propagated into the density field through the relation $p=c^2\rho'$.

\vspace{0.5em}

The density reconstruction is important because it shows that the proposed inverse framework is not limited to recovering only the directly predicted variables. Once pressure and sound speed are estimated, the density perturbation can also be obtained in a physically consistent manner. This is valuable because inverse acoustic problems often require reconstruction of the complete acoustic state, not only estimation of a single scalar parameter.

\vspace{0.5em}

The relatively low density error also supports the internal consistency of the recovered solution. If the estimated sound speed were inaccurate, the conversion from pressure to density perturbation would introduce a larger discrepancy. Therefore, the agreement in the reconstructed density field provides additional evidence that the learned pressure field and recovered sound speed are physically compatible.

\subsection{Relative Error Analysis}

\vspace{0.5em}

The relative error metrics provide a compact measure of both parameter-estimation accuracy and full-field reconstruction quality. For the baseline case initialized at $c_0=75~\mathrm{m/s}$, the reconstructed pressure, velocity, and density fields achieved errors on the order of
\begin{equation}
10^{-3}.
\end{equation}
Specifically, the baseline field errors were
\begin{align}
\varepsilon_p &= 7.140563\times 10^{-3}, \\
\varepsilon_u &= 7.263146\times 10^{-3}, \\
\varepsilon_{\rho} &= 7.626944\times 10^{-3}.
\end{align}
The corresponding relative sound-speed error was
\begin{equation}
e_c^{\mathrm{rel}} = 0.1452\%.
\end{equation}

\vspace{0.5em}

When the broader initial-guess study is considered, the field reconstruction errors vary depending on how far the initial sound-speed estimate is from the true value. For most tested cases, the pressure, velocity, and density errors remain on the order of $10^{-2}$, while the most challenging case, $c_0=10~\mathrm{m/s}$, produces field errors on the order of $10^{-1}$. However, even in this difficult case, the recovered sound speed remains within $0.5\%$ of the true value. This indicates that the inverse parameter estimation is more robust than the full-field reconstruction under extremely poor initialization.

\vspace{0.5em}

Several observations can be made from these results. First, for the baseline case, the pressure, velocity, and density errors are close in magnitude. This suggests that the reconstructed acoustic state is balanced and internally consistent. The model does not recover one field accurately at the expense of the others, which is important for a coupled pressure--velocity acoustic formulation.

\vspace{0.5em}

Second, the density error is slightly larger than the pressure and velocity errors. This is reasonable because density is obtained through postprocessing rather than direct prediction by the neural network. As a result, the density reconstruction is affected by both pressure-field error and sound-speed estimation error.

\vspace{0.5em}

Third, the sound-speed errors remain low across the full range of initial guesses. The relative error is below $0.5\%$ for all tested cases and below $0.05\%$ for initial guesses of $108~\mathrm{m/s}$ and above. This confirms that the inverse formulation is not limited to a single favorable initialization. Instead, the bounded slowness parameterization, arrival-time mismatch loss, trace-correlation loss, sparse sensor supervision, and PDE residual enforcement together provide a robust mechanism for identifying the correct propagation speed.

\vspace{0.5em}

Fourth, the training-history data support the effectiveness of the hybrid optimization strategy. In the baseline case, Adam reduced the loss sufficiently to bring the solution into a physically meaningful region, and the subsequent L-BFGS-B refinement further reduced the residual discrepancy. This behavior indicates that Adam is useful for the early nonlinear search, while L-BFGS-B improves local convergence after waveform alignment has been achieved.

\vspace{0.5em}

Overall, the error analysis shows that the proposed PINN formulation can accurately estimate the sound speed and reconstruct the acoustic fields from sparse observations. The results also demonstrate that the combination of sensor-data loss, PDE residual minimization, boundary enforcement, waveform correlation, arrival-time matching, and bounded slowness learning is well suited for one-dimensional inverse acoustic parameter estimation.

\vspace{0.5em}

A broader implication of these findings is that the framework provides a strong proof of concept for physics-informed inverse acoustics. Although the present study is based on synthetic data and a one-dimensional linear acoustic model, the low sound-speed errors and consistent field reconstructions suggest that the method can be extended to more challenging cases, including noisy measurements, unknown source characteristics, multidimensional domains, and experimental acoustic datasets \citep{jagtap2020extended}.
```

\vspace{0.5em}

\subsection{Discussion}

\vspace{0.5em}

The results obtained in the present study demonstrate that the proposed physics-informed neural network framework is effective for solving a one-dimensional inverse acoustic problem with sparse measurements. The model was able to recover the unknown sound speed with high accuracy even when initialized far from the true value. This is an important outcome because it shows that the inverse formulation is not merely performing local correction around a good initial guess, but is capable of guiding the solution toward the correct physical regime through the combined influence of data, physics, and waveform-based constraints.

\vspace{0.5em}

A key observation from the results is that the recovery of sound speed was strongly supported by the arrival-time mismatch loss and the trace-correlation loss. In wave propagation problems, the sound speed primarily controls the travel time and phase of the disturbance. If only pointwise mean-squared error were used, the optimization could become sensitive to amplitude mismatch without fully correcting the propagation delay. By incorporating arrival-time information, the inverse framework directly targeted the most informative feature for parameter recovery. Similarly, the trace-correlation loss improved agreement in waveform shape, which helped the model align the observed and predicted signals more robustly across the sensor locations. These additional terms therefore played a central role in stabilizing the inverse learning process.

\vspace{0.5em}

The pressure and velocity reconstructions also confirm that the first-order pressure--velocity formulation is appropriate for the present problem. Since both variables are predicted directly by the neural network and constrained by the coupled linearized Euler equations, the resulting fields remain physically consistent. This is reflected in the similar relative errors obtained for pressure and velocity. Such agreement suggests that the PINN did not overfit one variable independently of the other, but instead learned the coupled acoustic dynamics in a balanced manner.

\vspace{0.5em}

The reconstructed density perturbation field further supports the reliability of the method. Although density was not predicted directly by the neural network, it was recovered from the learned pressure field and estimated sound speed using the constitutive relation
\begin{equation}
\hat{\rho}'(x,t)=\frac{\hat{p}(x,t)}{(c^{*})^2}.
\end{equation}
The fact that the density error remained of the same order as the pressure and velocity errors indicates that the recovered sound speed is physically compatible with the reconstructed wave field. This is an important result because it shows that the inverse solution is internally consistent across multiple acoustic quantities.

\vspace{0.5em}

Another significant aspect of the methodology is the bounded slowness parameterization. Since the sound speed enters the acoustic equations through the nonlinear term $c^2$, directly optimizing $c$ without constraints could lead to unstable or nonphysical intermediate values during training. The bounded slowness formulation avoids this difficulty by ensuring that the optimizer searches only within an admissible physical interval. This contributes to the robustness of the inverse solution and provides a more reliable training path, especially when the initial guess is poor.

\vspace{0.5em}

The two-stage training strategy also proved to be beneficial. In the first stage, the model focused on the early-time portion of the waveform, where the dominant arrival carries strong information about sound speed. In the second stage, the full dataset and stronger physics enforcement were used to refine the global field reconstruction. This staged approach reflects the physics of the problem: first identify the correct propagation timing, then refine the solution to satisfy the governing equations more strictly. The improvement observed from the initial epochs to the final refined solution indicates that this curriculum-based strategy helps prevent the optimizer from becoming trapped in poor local minima during the early phase of inversion.

\vspace{0.5em}

The hybrid optimization strategy based on Adam followed by L-BFGS-B also contributed to the final accuracy. Adam was effective in the early nonlinear search phase, where large-scale corrections to the sound speed and waveform shape were required. Once the solution entered a physically meaningful basin, L-BFGS-B provided local refinement and reduced the residual discrepancy further. This behavior is consistent with the known strengths of these optimizers in PINN applications, and the present results confirm that their combination is suitable for inverse acoustics.

\vspace{0.5em}

Despite the strong performance of the proposed framework, some limitations should be noted. First, the present study is based on synthetic data generated from an analytical right-traveling wave solution. This is appropriate for method validation, but real experimental measurements may include noise, sensor bias, imperfect boundary behavior, and source uncertainties that are not represented here. Second, the problem is one-dimensional and assumes linear acoustics in a homogeneous medium. More complex practical problems may involve multidimensional propagation, reflections, heterogeneity, damping, or nonlinear effects. Third, the current formulation assumes that the ambient density is known and only the sound speed is unknown. In more general inverse problems, multiple parameters may need to be estimated simultaneously, which would increase the difficulty of the optimization.

\vspace{0.5em}

Nevertheless, the present results provide a strong proof of concept. The proposed PINN formulation successfully combines sparse measurements, governing equations, travel-time information, and waveform similarity into a unified inverse-learning framework. The low reconstruction errors obtained for pressure, velocity, density perturbation, and sound speed indicate that the methodology is well suited for inverse acoustic parameter estimation under limited-data conditions.

\section{Conclusions and Future Work}

In this work, a physics-informed neural network framework was developed for a one-dimensional inverse acoustic problem in air. The objective was to estimate the unknown sound speed from sparse pressure and particle-velocity measurements while simultaneously reconstructing the spatio-temporal acoustic field. The governing model was based on the linearized Euler equations in pressure--velocity form, and synthetic reference data were generated using a right-traveling Ricker-wavelet excitation.

\vspace{0.5em}

The proposed methodology combined several important elements within a single inverse framework: sparse sensor data loss, physics residual loss, boundary-condition loss, arrival-time mismatch loss, and trace-correlation loss. In addition, the sound speed was represented through a bounded slowness parameterization, which ensured physically admissible estimates during optimization. A two-stage training strategy was employed to first emphasize waveform alignment and travel-time recovery, followed by stronger global physics enforcement. The optimization process was carried out using Adam for coarse training and L-BFGS-B for optional local refinement.

\vspace{0.5em}

The results showed that the framework was able to recover the true sound speed with high accuracy despite starting from a poor initial guess. The final sound-speed error remained very small, and the reconstructed pressure, velocity, and density perturbation fields all exhibited low relative $L_2$ errors with respect to the analytical reference solution. These findings demonstrate that the proposed inverse PINN is capable of accurately identifying the propagation parameter and reconstructing the full acoustic state from only sparse observations.

\vspace{0.5em}

The study therefore confirms that physics-informed learning is a promising approach for inverse acoustics, especially in situations where full-field data are unavailable. By embedding the governing equations directly into the learning process, the model is able to extrapolate beyond the sensor locations while preserving physical consistency throughout the computational domain. This provides an advantage over purely data-driven regression methods, which may fit sparse observations without respecting the underlying wave physics.

\vspace{0.5em}

Several directions for future work follow naturally from the present study. One extension is to test the method under noisy measurements and reduced sensor availability in order to evaluate robustness under more realistic inverse conditions \citep{zhang2019quantifying,luan2025physics}. Another important direction is to treat additional physical quantities as unknowns, such as density, impedance, or source characteristics, thereby moving toward a more general multi-parameter inversion framework. The methodology may also be extended to two-dimensional and three-dimensional acoustic wave propagation, where the inverse problem becomes more challenging but also more relevant to practical applications\citep{chen2025frequency,wang2023acoustic,masuyama2025physics}. Finally, application to experimentally measured acoustic data would provide an important next step in assessing the practical utility of the method \citep{luan2025acoustic}.

\vspace{0.5em}

Overall, the present work establishes a clear computational foundation for inverse sound-speed estimation using physics-informed neural networks. The combination of sparse-data supervision, equation-based regularization, travel-time constraints, and bounded parameter learning provides an effective and physically interpretable strategy for acoustic field reconstruction and parameter inversion.

\section*{Acknowledgements}
We would like to acknowledge the U.S. Department of Defense (DOD Equipment Project: W911NF-24-1-0267, PI: Kumar; DOD Equipment Project: W911NF-24-1-0365, PI: Yang) and Department of Energy (Grande CARES Project: DE-NA0004108, PI: Kumar). Drs. Rodriguez and Kumar would like to acknowledge the Department of Mechanical and Industrial Engineering, College of Engineering, at Texas A\&M University-Kingsville, for faculty startup support.




\bibliographystyle{elsarticle-harv} 
\bibliography{example}






\end{document}